\documentclass[%
 reprint,
superscriptaddress,
footinbib,
 amsmath,amssymb,
 aps,
prl, 
preprintnumbers
]{revtex4-2}

\usepackage{aas_macros}
\usepackage{graphicx}%
\graphicspath{{./}{figures/}}
\usepackage{dcolumn}%
\usepackage{bm}%
\usepackage[usenames,dvipsnames]{xcolor}
\usepackage{hyperref}%
\usepackage{orcidlink}%
\hypersetup{
	colorlinks=true,
	citecolor=NavyBlue,
	linkcolor=NavyBlue,
	urlcolor=NavyBlue,
}

\usepackage{epsfig}
\usepackage{url}
\usepackage[normalem]{ulem}
\usepackage{latexsym}
\usepackage{epsfig}
\usepackage{amsmath}
\usepackage{amssymb}
\usepackage{wasysym}
\usepackage{graphicx}
\usepackage{verbatim}
\usepackage{enumerate,mdwlist}%
\usepackage[titletoc]{appendix}
\usepackage{amsfonts}
\usepackage{mathrsfs}
\usepackage{pgfplots}
\usepackage[export]{adjustbox}
\usepackage{bbold}

\newcommand{\lettersection}[1]{\textbf{\emph{#1}}.---}

\newcommand{\rs}{r_{*}}

\newcommand{\diff}{{\rm d}}

\newcommand{\bigO}{\mathcal{O}}

\newcommand{\GSNCode}{\texttt{GeneralizedSasakiNakamura.jl}}
\newcommand{\GenericITP}{\texttt{GenericITP.jl}}

\newcommand{\SM}{Supplemental Material}

\newcommand{\e}{\mathrm{e}}

\usepackage[acronym]{glossaries}
\newacronym{GSN}{GSN}{generalized Sasaki--Nakamura}
\newacronym{SN}{SN}{Sasaki--Nakamura}
\newacronym{MST}{MST}{Mano--Suzuki--Takasugi}
\newacronym{NP}{NP}{Newman--Penrose}
\newacronym{BH}{BH}{black hole}
\newacronym{LSO}{LSO}{last stable orbit}
\newacronym{SMBH}{SMBH}{supermassive black hole}
\newacronym{LR}{LR}{light ring}
\newacronym{ITP}{ITP}{inspiral-transition-to-plunge}
\newacronym{GW}{GW}{gravitational wave}
\newacronym{ODE}{ODE}{ordinary differential equation}
\newacronym{PDE}{PDE}{partial differential equation}
\newacronym{GDT}{GDT}{Generalized Darboux Transformation}
\newacronym{EMRI}{EMRI}{extreme mass-ratio inspiral}
\newacronym{LIGO}{LIGO}{Laser Interferometer Gravitational-Wave Observatory}
\newacronym{LISA}{LISA}{Laser Interferometer Space Antenna}
\newacronym{DECIGO}{DECIGO}{Deci-hertz Interferometer Gravitational wave Observatory}
\newacronym{ISCO}{ISCO}{innermost stable circular orbit}
\newacronym{ISSO}{ISSO}{innermost stable spherical orbit}
\newacronym{ISEM}{ISEM}{iterative series expansion matching}
\newacronym{AD}{AD}{automatic differentiation}
\newacronym{SVD}{SVD}{singular value decomposition}
\newacronym{IBP}{IBP}{integration by parts}
\newacronym{NIA}{NIA}{negative imaginary axis}
\newacronym{SWSH}{SWSH}{spin-weighted spheroidal harmonic}
\newacronym{BL}{BL}{Boyer--Lindquist}
\newacronym{FT}{FT}{Fourier transform}
\newacronym{ZFL}{ZFL}{zero frequency limit}
\newacronym{QNM}{QNM}{quasinormal mode}
\newacronym{RW}{RW}{Regge--Wheeler}
\newacronym{ECO}{ECO}{exotic compact object}
\newacronym{TS}{TS}{Teukolsky--Starobinsky}
\newacronym{SNR}{SNR}{signal-to-noise ratio}
\newacronym{NR}{NR}{numerical relativity}

\makeatletter
\newcommand*{\glsplainhyperlink}[2]{%
  \colorlet{currenttext}{.}%
  \colorlet{currentlink}{\@linkcolor}%
  \hypersetup{linkcolor=currenttext}%
  \hyperlink{#1}{#2}%
  \hypersetup{linkcolor=currentlink}%
}
\let\@glslink\glsplainhyperlink
\makeatother

\begin{document}
\preprint{RESCEU-38/26}

\title{Orbital Fingerprints in Late-time Tails}
\author{Yucheng Yin\,\orcidlink{0009-0000-1715-731X}}
\email{yyin@caltech.edu}
\affiliation{Leinweber Forum for Theoretical Physics, California Institute of Technology, Pasadena, CA 91125, USA}
\affiliation{TAPIR, Walter Burke Institute for Theoretical Physics, California Institute of Technology, Pasadena, CA 91125, USA}
\author{Rico K. L. Lo\,\orcidlink{0000-0003-1561-6716}}
\affiliation{Institute for Cosmic Ray Research, The University of Tokyo, Chiba 277-8582, Japan}
\author{Daiki Watarai\,\orcidlink{0009-0002-7569-5823}}
\affiliation{TAPIR, Walter Burke Institute for Theoretical Physics, California Institute of Technology, Pasadena, CA 91125, USA}
\affiliation{Research Center for the Early Universe (RESCEU), Graduate School of Science, The University of Tokyo, Tokyo 113-0033, Japan}
\author{Yanbei Chen\,\orcidlink{0000-0002-9730-9463}}
\affiliation{TAPIR, Walter Burke Institute for Theoretical Physics, California Institute of Technology, Pasadena, CA 91125, USA}

\date{\today}%

\begin{abstract}
The ringdown of a perturbed black hole is a superposition of exponentially decaying quasinormal modes and a late-time tail. The tail is usually viewed as a simple power law that carries little information about the perturbation that excites it. We show that the tail in fact carries imprints of the orbit for a point particle on a generic inspiral-transition-to-plunge (ITP) into a Kerr black hole. ITPs originating at the innermost stable circular orbit produce weak tails whose amplitudes are exponentially suppressed by spin. Eccentricity enhances the tails, causing them to overtake the quasinormal-mode contribution much earlier. In inclined orbits, nodal precession induces a drift in the tail phase at a rate proportional to the azimuthal mode number $m$.
\end{abstract}

\maketitle

\glsresetall
\lettersection{Introduction} Tests of gravity and \gls{BH} spectroscopy with binary ringdown signals have been extensively performed since the first \gls{GW} detection. 
Higher-SNR events~\cite{LIGOScientific:2025slb,LIGOScientific:2025rid} and improved detector sensitivity~\cite{Punturo:2010zza,Reitze:2019iox,Colpi:2024xhw} allow \gls{GW} signals to be measured more precisely, demanding more accurate ringdown waveform models that capture finer structures. 

A perturbed \gls{BH} rings down with a series of \glspl{QNM}, which decay exponentially and dominate the early ringdown~\cite{Vishveshwara:1970zz,Berti:2025hly}. Earlier perturbations outside the \gls{BH}, backscattered by the long-range gravitational potential, can also form a power-law tail at infinity~\cite{Price:1971fb,Price:1972pw}. The tail takes over the \glspl{QNM} at late times~\cite{Gundlach:1993tp,Barack:1999st,Hod:1999ci}. Mathematically, \glspl{QNM} and the tail are associated with contributions from the poles and the branch-cut of the \gls{BH} Green function~\cite{Leaver:1986gd,Andersson:1996cm,Casals:2012ng,Casals:2016soq}.

Astrophysical perturbations, such as \gls{BH} mergers and extreme mass-ratio plunges, excite both the \glspl{QNM} and the tail, \glspl{QNM} (which we study in a companion letter~\cite{CompanionQNM}) have been thought to dominate. Nevertheless, recent \gls{NR} simulations showed that eccentric and head-on mergers lead to stronger tails (than quasicircular mergers) and might be detectable by next-generation detectors~\cite{DeAmicis:2024eoy,Ma:2024hzq}. It was also recently shown that tails can arise from nonlinearity~\cite{Okuzumi:2008ej,Cardoso:2024jme,Ling:2025wfv}. 

\gls{BH} perturbation theory offers a computationally efficient and theoretically clean way to study the tail of extreme mass-ratio plunges across \gls{BH} spins and orbital configurations, where \gls{NR} simulations remain costly. The tail of a plunge from the \gls{ISCO} was found to be negligibly small~\cite{DeAmicis:2026wqd,Ma:2026qbq,Kuntz:2026crc}, whereas eccentric plunges produce much stronger tails than quasicircular plunges~\cite{Albanesi:2023bgi,DeAmicis:2024not,Islam:2024vro,Islam:2025wci}. Studies of eccentric plunges are largely limited to equatorial orbits, mostly in the Schwarzschild limit with time-domain solvers~\cite{Sundararajan:2008zm,Bernuzzi:2011aj}, with only limited studies in Kerr spacetime~\cite{Islam:2025wci,Su:2026gmp}.

In a companion paper~\cite{CompanionPaper}, we developed a method to construct the \gls{ITP} trajectory of generic orbits with both eccentricity and inclination. We compute the waveform of the \gls{ITP} with a frequency-domain solver~\cite{Lo:2023fvv,Yin:2025kls,Lo:2025njp,Lo:2025lpo}, avoiding long time-domain evolutions while remaining highly accurate. We obtain the tail both by transforming the waveform to the time domain at late times and from the definition of the tail as the branch-cut integral.

\begin{figure*}[htpb!]
    \centering
    \includegraphics[width=\textwidth]{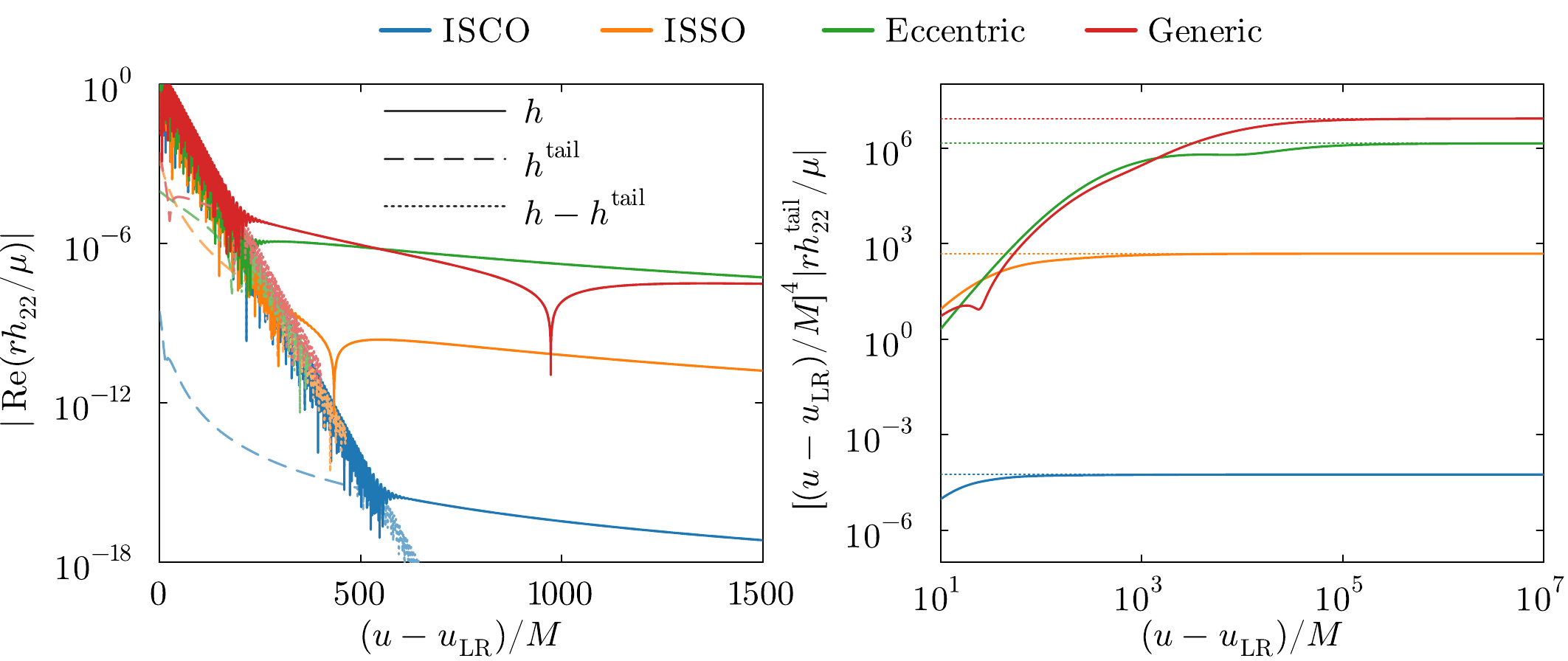}
    \caption{The $\ell=m=2$ waveforms of the four fiducial \glspl{ITP} after the \acrshort{LR} crossing. The four \acrshortpl{ITP} have $a=0.9M$ and $\mu/M=10^{-5}$, and each color is one \acrshort{ITP}, as labeled. Left: $|\mathrm{Re}(rh_{22}/\mu)|$ of the total waveform (solid), the tail (dashed), and their difference (dotted). Right: $[(u-u_{\rm LR})/M]^4|rh_{22}^{\rm tail}/\mu|$, with dotted lines marking the asymptotic values.}
    \label{fig:PlungeWaveforms}
\end{figure*}

In this \textit{Letter}, we combine numerical waveforms with analytic calculations to study the late-time tails of generic \glspl{ITP} in Kerr spacetime. An abrupt turn-on of the source, as is common when the trajectory starts near the \gls{ISCO}~\cite{Sundararajan:2008zm,Bernuzzi:2011aj,DeAmicis:2024not}, produces an artificial tail far above the physical tail. Extending the orbit backward into the last part of the inspiral and turning on the source smoothly removes the artificial tail. We show the tail amplitudes of \gls{ISCO} \glspl{ITP} free of turn-on artifacts. For eccentric \glspl{ITP}, the tail is enhanced, consistent with previous work~\cite{Albanesi:2023bgi,DeAmicis:2024not,Islam:2024vro,Islam:2025wci}. We explain the origin of the enhancement and obtain the time at which the tail takes over from the \glspl{QNM} across spins and eccentricities. For inclined \glspl{ITP}, we find that the orbital precession is imprinted on the early part of the tail as a slow drift of the tail's phase. Different orbital morphologies thus leave different fingerprints on the tail. We use geometric units $G=c=1$ throughout. The orbital eccentricity $e$ and inclination $x=\cos\iota$ of an \gls{ITP} trajectory are defined on the separatrix~\cite{CompanionPaper}.

\lettersection{Late-time tails of generic \acrshortpl{ITP}} A point particle of mass $\mu$ follows an \gls{ITP} trajectory~\cite{Ori:2000zn,Apte:2019txp} before falling into a Kerr \gls{BH} of mass $M$ and spin $a$. We construct the trajectories and compute the waveforms at infinity~\cite{Teukolsky:1973ha,Sasaki:2003xr} as in Ref.~\cite{CompanionPaper}. After the particle crosses the \gls{LR} at the retarded time $u_{\rm LR}$, the waveform enters the ringdown, which is first dominated by the \glspl{QNM}~\cite{CompanionQNM}.

Typically after a few hundred $M$, the exponentially decaying \glspl{QNM} fall below the power-law tail, which then dominates the late-time ringdown. We follow the define of the tail as the contribution of the branch cut on the \gls{NIA} to the inverse Fourier transform of the waveform~\cite{Leaver:1986gd,Andersson:1996cm,Casals:2012ng,Casals:2015nja,Casals:2016soq,Casals:2026cko,Gupta:2026szn,Su:2026fvj,Su:2026gmp}. As derived in the \SM~\cite{SupplementalMaterial} (see also Refs.~\cite{Mano:1996vt,LeTiec:2020bos,Chia:2020yla,McKechan:2010kp} therein), it reads
\begin{equation}\label{eq:tail_cut}
    \frac{r}{\mu}h_{\ell m}^{\rm tail}(u)=i\int_0^\infty\Delta\tilde h_{\ell m}(\eta)\,\e^{-\eta u}\diff\eta,
\end{equation}
where $u=t-\rs$ and $\Delta\tilde h_{\ell m}(\eta)$ is the jump of the frequency-domain waveform of the $(\ell,m)$ mode across the \gls{NIA} at $\omega=-i\eta$.

Figure~\ref{fig:PlungeWaveforms} shows the $\ell=m=2$ ringdown waveforms of four fiducial \gls{ITP} trajectories, the same as in the companion letter~\mbox{\cite{CompanionQNM}}. They have $a=0.9M$, $\mu/M=10^{-5}$ and cover the \gls{ISCO}, the \gls{ISSO} with $x=0.5$, the equatorial eccentric orbit with $e=0.85$, and the generic orbit with $(e,x)=(0.85,0.5)$.\footnote{The fiducial \glspl{ITP} have mass ratio $\mu/M=10^{-5}$. In the notation of Ref.~\cite{CompanionPaper}, the eccentric one has the plunge parameter $U_a=0.2$, and the generic one has $(U_a,\chi_a)=(0.2,\pi/2)$. The \gls{ISSO} one has the polar phase $\chi_a=3\pi/2$ at its last crossing of the \gls{ISSO} radius before the plunge.} In the left panel, the solid lines are the total waveforms obtained by numerically transforming the frequency-domain waveforms into the time domain, and the dashed lines are the tails computed directly from Eq.~\eqref{eq:tail_cut}. Subtracting the tail from the total waveform recovers the \gls{QNM} part of the ringdown, which keeps decaying exponentially.

The tails behave very differently for different trajectories, especially in their amplitudes and in the times at which they take over from the \glspl{QNM}. Specifically, the real parts of the \gls{ISSO} and generic tails pass through zero at $u-u_{\rm LR}\approx430M$ and $970M$, respectively, which appears as a dip in Fig.~\ref{fig:PlungeWaveforms}. The zero crossing comes from the orbital precession of inclined \glspl{ITP} (which we discuss latter). The tail amplitudes also differ by orders of magnitude among different trajectories. Eccentricity strongly enhances the tail, and inclination also raises it. A stronger tail takes over earlier and a \gls{QNM} fit that ignores the tail then returns biased amplitudes, as shown in the \SM\ of Ref.~\cite{CompanionQNM}. Since the \gls{QNM} part decays at the same rate in all cases, the tail amplitude alone determines how early the tail takes over.

The most straightforward way to quantify the tail amplitude is to extract it from the time-domain waveform at late times. The right panel of Fig.~\ref{fig:PlungeWaveforms} shows that the tail multiplied by $(u-u_{\rm LR})^4$ approaches a constant. At earlier times, $(u-u_{\rm LR})^4h_{22}$ still contains the \glspl{QNM} and subleading terms of order $u^{-5}\ln u$, and the choice of the origin $u_{\rm LR}$ changes only the subleading terms. The tail therefore decays as $(u-u_{\rm LR})^{-4}$, and the constant defines the asymptotic tail amplitude~\footnote{Here and in Fig.~\ref{fig:PlungeWaveforms}, $h_{22}$ is taken before the angular factor, which reduces to ${}_{-2}Y_{22}(\theta)\e^{2i\varphi}$ at late times (see the \SM).}
\begin{equation}\label{eq:tail_amplitude}
    c_{22}=\lim_{u\to\infty}
    \left(\frac{u-u_{\rm LR}}{M}\right)^4\frac{r}{\mu}\,h_{22}(u).
\end{equation}
For example, $|c_{22}|$ is $5.7\times10^{-5}$ for the \gls{ISCO} \gls{ITP} and $8.4\times10^{6}$ for the generic \gls{ITP}.

\begin{table*}[htpb!]
    \caption{Tail amplitudes $|c_{22}^{\rm ISCO}|$ of prograde \gls{ISCO} \glspl{ITP} computed along the critical \acrshort{ISCO} geodesic.}
    \label{tab:isco_tail_catalog}
    \centering
    \begin{ruledtabular}
    \begin{tabular}{lcccccccccc}
    $a/M$ & $0$ & $0.1$ & $0.2$ & $0.3$ & $0.4$ & $0.5$ & $0.6$ & $0.7$ & $0.8$ & $0.9$ \\
    \hline
    $|c_{22}^{\rm ISCO}|$ & $14.57$ & $9.364$ & $5.671$ & $3.179$ & $1.605$ & $0.6979$ & $0.2417$ & $0.05669$ & $5.978\times10^{-3}$ & $5.693\times10^{-5}$ \\
    \end{tabular}
    \end{ruledtabular}
\end{table*}

From Eq.~\eqref{eq:tail_cut} we also see that in the limit $u\to\infty$ only small $\eta$ contributes to the integral, due to the exponentially decaying factor $\e^{-\eta u}$. The tail amplitude is thus determined by the zero-frequency limit of the waveform. The same coefficient thus follows from
\begin{equation}\label{eq:tail_amplitude_omega}
    c_{\ell m}=\frac{4\pi(-1)^{\ell+1}(\ell+1)!}{M^{\ell+1}}\lim_{\omega\to0}\frac{\tilde h_{\ell m}(\omega)}{(-i\omega)^{\ell}},
\end{equation}
which applies to any $(\ell,m)$, with the tail decaying as $(u-u_{\rm LR})^{-(\ell+2)}$~\cite{Gundlach:1993tp,Barack:1999st}. We confirm this decay numerically up to $\ell=6$ in the \SM. For $\ell=m=2$ it reduces to Eq.~\eqref{eq:tail_amplitude}. We can thus compute the tail amplitude with these two independent methods to verify each other.

The $u^{-(\ell+2)}$ decay has a simple explanation. Radiation emitted by the particle is partly scattered back by the long-range gravitational potential of the \gls{BH} and arrives at the observer with a delay. The tail at time $u$ thus collects the radiation emitted along the whole past trajectory, and the radiation emitted at the retarded time $u'$ contributes with the factor $(u-u')^{-(\ell+2)}$, as known from the post-Newtonian theory~\cite{Blanchet:1987wq,Blanchet:1992br,Poisson:2002jz,DeAmicis:2024not}. Treating the particle as a quadrupole source in the weak field, we obtain for the $\ell=2$ modes
\begin{equation}\label{eq:tail_history}
    h_{2m}^{\rm tail}(u)\propto\int_{\gamma}
    \frac{r_p^2\,Y_{2m}(\theta_p)\,\e^{-im\varphi_p}}{(u-u')^4}\diff u',
\end{equation}
where the integral runs along the trajectory $\gamma$ of the particle, $(r_p,\theta_p,\varphi_p)$ is the position of the particle at the retarded time $u'$, and $Y_{2m}$ is the spherical harmonic. Equation~(\ref{eq:tail_history}) is the leading weak-field tail of a quadrupole source, and its prefactor is given in the \SM. In the following sections we use Eq.~\eqref{eq:tail_history} to illustrate the results qualitatively, while all quantitative results are computed from Eq.~\eqref{eq:tail_cut}. The derivation of Eqs.~\eqref{eq:tail_cut}-\eqref{eq:tail_history} is given in the \SM.

\lettersection{Suppressed tails of \acrshort{ISCO} \acrshortpl{ITP}} Figure~\ref{fig:PlungeWaveforms} shows that the tail of the \gls{ISCO} \gls{ITP} is much lower than those of the other three. The reason is clear from Eq.~\eqref{eq:tail_history}. For a quasi-circular orbit, $r_p$ stays close to the \gls{ISCO} radius and $\theta_p=\pi/2$, so the only varying factor in the integrand is the phase $\e^{-im\varphi_p}$. Against the slowly varying weight $(u-u')^{-4}$, this phase oscillates many times and its contributions cancel. Only the small asymmetry from the plunge breaks this cancellation. A similar suppression of the tail of oscillatory sources was found in Ref.~\cite{Vega:2026lfs}. The tail is therefore very small, with $|rh_{22}^{\rm tail}/\mu|\sim10^{-16}$ at $u-u_{\rm LR}\simeq1000M$ for $a=0.9M$. In the limit $\mu\to0$, the tail amplitude depends only on the spin, and we denote it by $c_{22}^{\rm ISCO}(a)$.  We tabulate $|c_{22}^{\rm ISCO}|$ for prograde \gls{ISCO} \glspl{ITP} in Table~\ref{tab:isco_tail_catalog}. \footnote{The values are computed directly from the zero-frequency limit along the critical \gls{ISCO} geodesic. They agree to all quoted digits with the zero-frequency limits of the numerical waveforms, extrapolated to $\mu\to0$ (see the \SM).}

\begin{figure}[htpb!]
    \centering
    \includegraphics[width=\columnwidth]{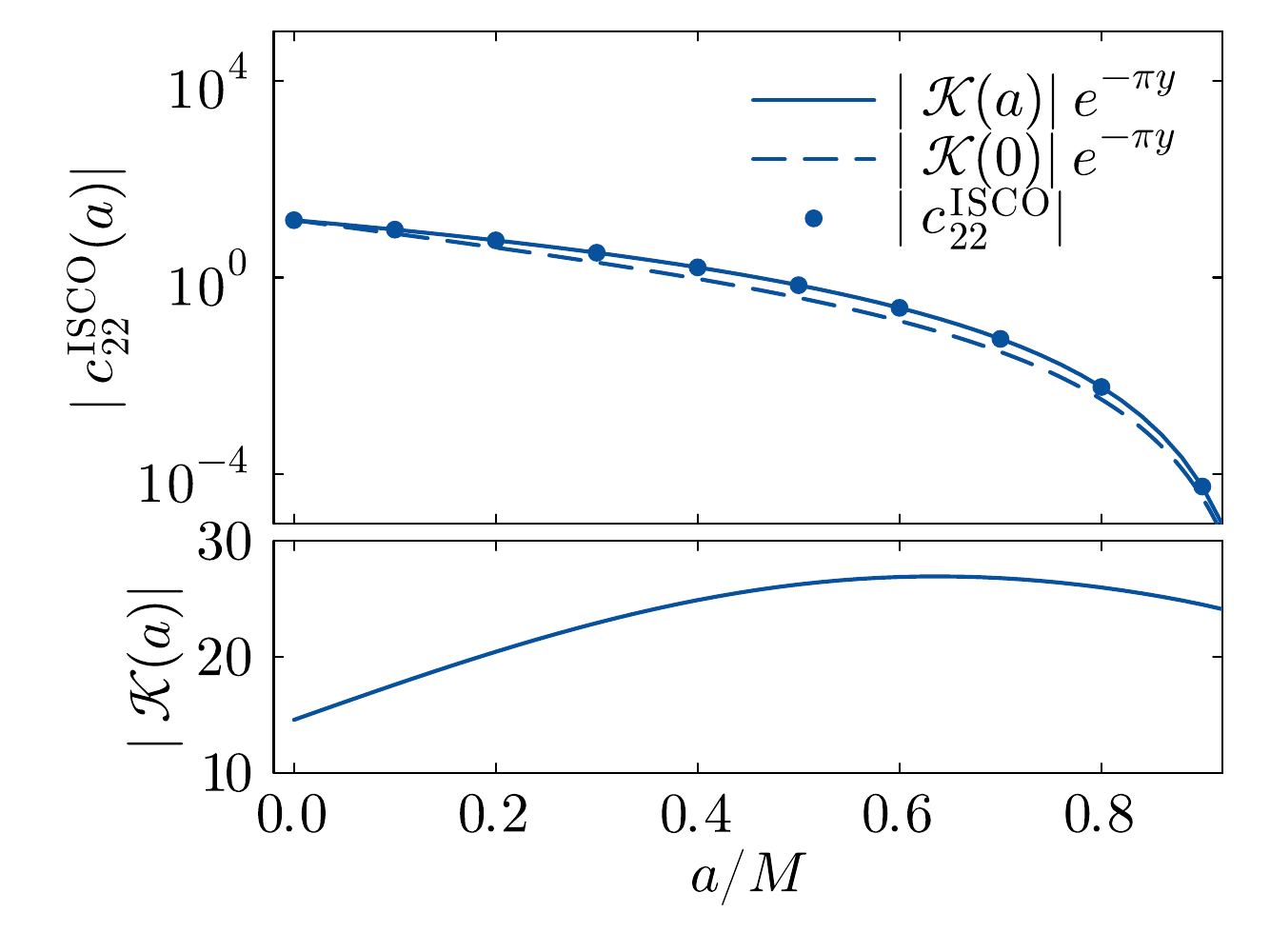}
    \caption{Tail amplitude $|c_{22}^{\rm ISCO}|$ of prograde \gls{ISCO} \glspl{ITP} as a function of spin $a/M$. Top: values from Table~\ref{tab:isco_tail_catalog} (points), $|\mathcal{K}(a)|\e^{-\pi y}$ (solid), and $|\mathcal{K}(0)|\e^{-\pi y}$ (dashed). Bottom: the prefactor $|\mathcal{K}(a)|$.}
    \label{fig:tail_spin}
\end{figure}

Table~\ref{tab:isco_tail_catalog} shows that the tail amplitude drops steeply with the spin. In the \SM\ we derive this dependence analytically as
\begin{equation}\label{eq:isco_tail_spin}
    c_{22}^{\rm ISCO}(a)=\mathcal{K}(a)\,\e^{-\pi y(a)},\quad y(a)=\frac{m\Omega_{\rm H}}{\kappa},
\end{equation}
where $\Omega_{\rm H}$ and $\kappa$ are the angular velocity and the surface gravity of the horizon, respectively, and $\mathcal{K}(a)$ is a slowly varying function computed directly along the critical \gls{ISCO} geodesic~\cite{Mummery:2022ana,Dyson:2023fws}, as derived in the \SM. Figure~\ref{fig:tail_spin} shows that the values in Table~\ref{tab:isco_tail_catalog} agree very well with Eq.~\eqref{eq:isco_tail_spin}. Although the exponential factor $\e^{-\pi y}$ carries most of the spin dependence, the slowly varying prefactor $\mathcal{K}$ is still important. The dashed line in Fig.~\ref{fig:tail_spin} shows that $\mathcal{K}(0)\e^{-\pi y}$, with $\mathcal{K}$ fixed at its value at $a=0$, underestimates the values in Table~\ref{tab:isco_tail_catalog} by up to a factor of $1.85$ near $a=0.6M$. The spin dependence of $\mathcal{K}$ is shown in the bottom panel.

The factor $\e^{-\pi y}$ has a simple physical origin. Near the end of the plunge, the particle corotates with the horizon at $\Omega_{\rm H}$ while the source amplitude fades as $\e^{-\kappa u}$~\cite{Mino:2008at,Zimmerman:2011dx,Kubota:2026qjh}. During the fading time $1/\kappa$, the source phase $m\varphi_p$ advances by $y=m\Omega_{\rm H}/\kappa$. For a small spin, the source fades before rotating appreciably, and the contributions to Eq.~\eqref{eq:tail_history} add up. For a large spin, the source rotates many times while fading, and the contributions cancel up to a residual proportional to $\e^{-\pi y}$.

The suppressed tail of \gls{ISCO} \glspl{ITP} is particularly sensitive to how the source is turned on. In practice, the source integral starts at some point on the trajectory, which is equivalent to multiplying the source by a step function. Because the physical tail comes only from the small asymmetry of the plunge, the extra asymmetry from the turn-on can easily dominate. For $a=0.9M$, a step function or even a smooth but short window makes the tail larger than the physical tail by six orders of magnitude. In the companion paper~\cite{CompanionPaper}, we therefore turn on the source with a wide erfc window, centered early enough to include a long history of the orbit.

A long history requires a long trajectory. A trajectory that contains only the plunge is too short, so we extend the orbit backward from the plunge through the transition into the inspiral. We then test different window functions with different turn-on lengths. The tail amplitudes from different windows disagree for short turn-ons and converge to the same value as the turn-on becomes longer and smoother~\footnote{We compare three smooth window functions over a range of turn-on lengths and extract the tail amplitude from each. The details and the convergence tests are given in the \SM.}. We use this convergence to check the values in Table~\ref{tab:isco_tail_catalog}. The suppressed tail of \gls{ISCO} \glspl{ITP} thus provides a stringent test of the source history in a waveform model.

\lettersection{Enhanced tails of eccentric \acrshortpl{ITP}} Unlike the tails of \gls{ISCO} \glspl{ITP}, the tails of eccentric \glspl{ITP} are insensitive to the turn-on of the source, because the orbital asymmetry from the eccentricity far exceeds the asymmetry from the turn-on~\cite{DeAmicis:2024not}. This asymmetry from the orbit itself makes the eccentric tails much larger, as shown in Fig.~\ref{fig:PlungeWaveforms}. Equation~\eqref{eq:tail_history} explains this enhancement. For an equatorial orbit, $\theta_p=\pi/2$ and the polar factor is a constant, so the tail is determined by the orbital average of $r_p^2\e^{-2i\varphi_p}$. This average nearly vanishes for a quasicircular orbit but not for an eccentric orbit.

In the Newtonian limit, the average can be computed analytically. For a Keplerian orbit with semi-latus rectum $p$ and eccentricity $e$,
\begin{equation}\label{eq:kepler_average}
    \left\langle r_p^2 \e^{-2i\varphi_p}\right\rangle=\frac{5}{2}\frac{p^2e^2}{(1-e^2)^2},
\end{equation}
which grows rapidly with the eccentricity. In an eccentric \gls{ITP}, the particle instead whirls around the pericenter before going out to the apocenter~\cite{CompanionPaper,PhysRevD.66.044002}, and the strong-field motion near the \gls{BH} prevents a closed form as simple as Eq.~\eqref{eq:isco_tail_spin}. We therefore compute the tail amplitude numerically. A higher eccentricity gives a larger tail amplitude, so the tail takes over from the \glspl{QNM} earlier, consistent with previous work~\cite{Albanesi:2023bgi,DeAmicis:2024not,Islam:2024vro,Islam:2025wci}. Reference~\cite{DeAmicis:2024not} also found that the tail amplitude comes mainly from the motion after the last apocenter and grows as the particle spends more time far from the \gls{BH}, in line with Eq.~\eqref{eq:kepler_average}.

\begin{figure}[htpb!]
    \centering
    \includegraphics[width=\columnwidth]{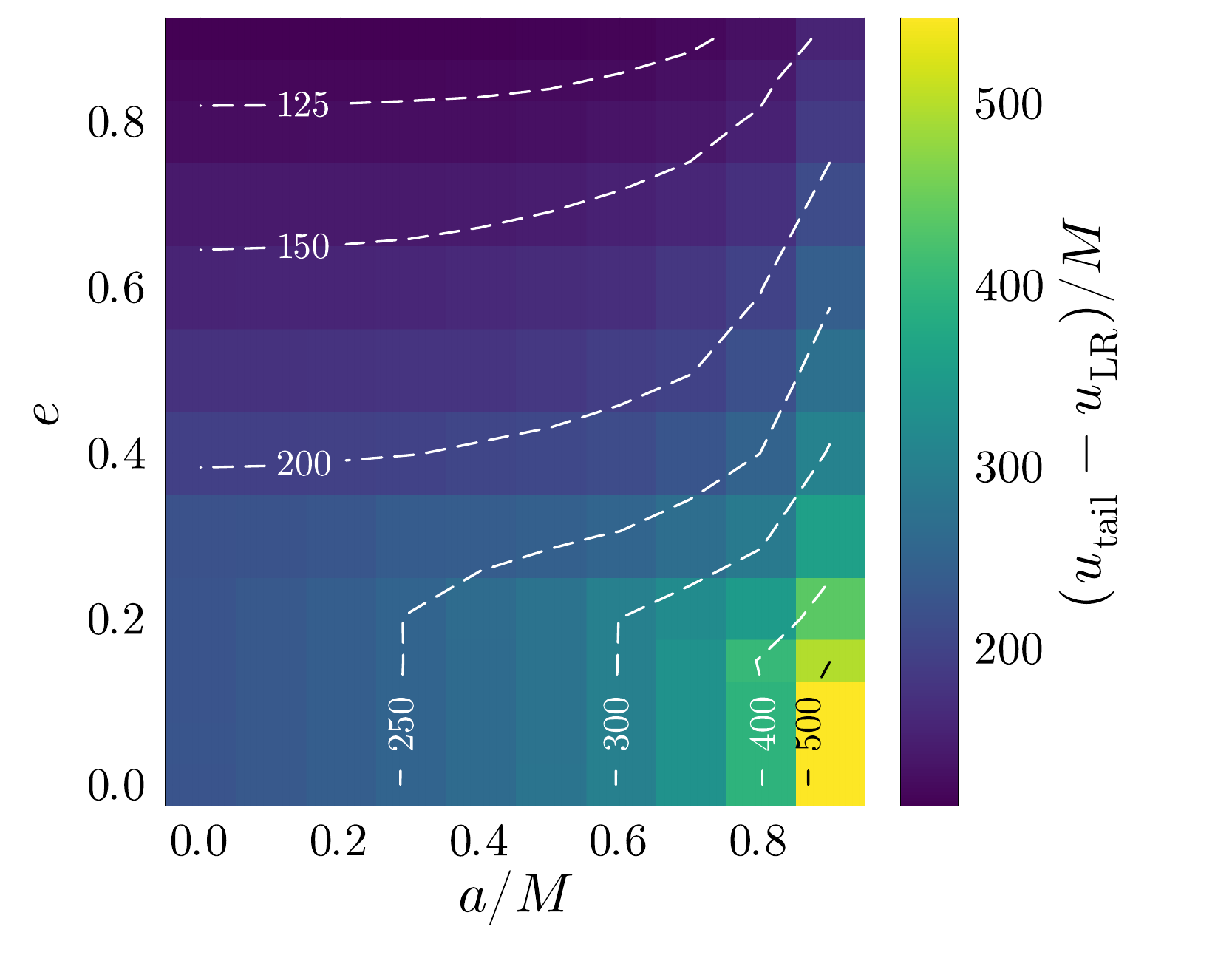}
    \caption{Takeover time $u_{\rm tail}-u_{\rm LR}$ of the $\ell=m=2$ tail for prograde equatorial \glspl{ITP}, as a function of spin $a/M$ and eccentricity $e$.}
    \label{fig:tail_onset}
\end{figure}

To quantify how much earlier the tail takes over, we compute the takeover time numerically. Figure~\ref{fig:tail_onset} shows $u_{\rm tail}-u_{\rm LR}$, where $u_{\rm tail}$ is the time at which the amplitude of the $\ell=m=2$ tail first equals that of the \glspl{QNM}~\cite{CompanionQNM}. At low eccentricities, the analysis of \gls{ISCO} \glspl{ITP} still applies, since the suppression $\e^{-\pi y}$ in Eq.~\eqref{eq:isco_tail_spin} comes from the end of the plunge near the horizon. A larger spin thus gives a lower tail and a later takeover. A higher eccentricity raises the asymmetry and gives a larger tail, and therefore an earlier takeover. In the most extreme case shown, $a=0$ and $e=0.9$, the tail takes over as early as $114M$ after the \gls{LR} crossing. Such an early takeover makes the tail a prominent part of the ringdown of highly eccentric \glspl{ITP}, which can also affect the \gls{QNM} fit (see the Supplemental Material of our companion letter~\cite{CompanionQNM}). The details of the analysis in this section are given in the \SM.

\lettersection{Precessing tails of inclined \acrshortpl{ITP}} While eccentricity adds asymmetry through the radial motion, inclination adds it through the nodal precession of the orbital plane. In Eq.~\eqref{eq:tail_history}, $r_p$ is nearly constant as for the \gls{ISCO}, while $\theta_p$ oscillates about $\pi/2$ and the orbital plane precesses. As shown in Fig.~7 of the companion paper~\cite{CompanionPaper}, the frequency spectra of these \glspl{ITP} carry the polar modulation at $\omega_{mk}=m\Omega_\varphi^{\rm w}+k\Omega_\theta^{\rm w}$, where $\Omega_\varphi^{\rm w}$ and $\Omega_\theta^{\rm w}$ are the azimuthal and polar frequencies of the whirl orbit, respectively~\cite{Hughes:1999bq,W_Schmidt_2002,Drasco:2005kz}. The orbital average selects the $k=-m$ harmonic, which is a quadrupole rotating at the nodal frequency $\Omega_{\rm node}^{\rm w}=\Omega_\varphi^{\rm w}-\Omega_\theta^{\rm w}$. This frequency reduces to the Lense--Thirring frequency $\Omega_{\rm LT}=2aM/r_p^3$ for small $a$~\cite{Lense:1918zz,Wilkins:1972rs}.

In the early part of the tail, the factor $\e^{-\eta u}$ in Eq.~\eqref{eq:tail_cut} still lets in frequencies with $|\eta(u-u_{\rm LR})|\lesssim1$. The precessing quadrupole at a frequency $|m|\Omega_{\rm node}^{\rm w}$ is among them as long as $\nu\equiv|m|\Omega_{\rm node}^{\rm w}(u-u_{\rm LR})\lesssim1$. Expanding Eq.~\eqref{eq:tail_history} in $\nu$, we find that the nodal frequency is imprinted onto the phase of the tail as
\begin{equation}\label{eq:tail_zeeman}
    \Omega_m\equiv\frac{\diff}{\diff u}\arg h_{2m}^{\rm tail}
    \simeq \frac{m}{2}\,\Omega_{\rm node}^{\rm w}\left[1+\mathcal{O}(\nu^2\ln\nu)\right].
\end{equation}

\begin{figure}[htpb!]
    \centering
    \includegraphics[width=\columnwidth]{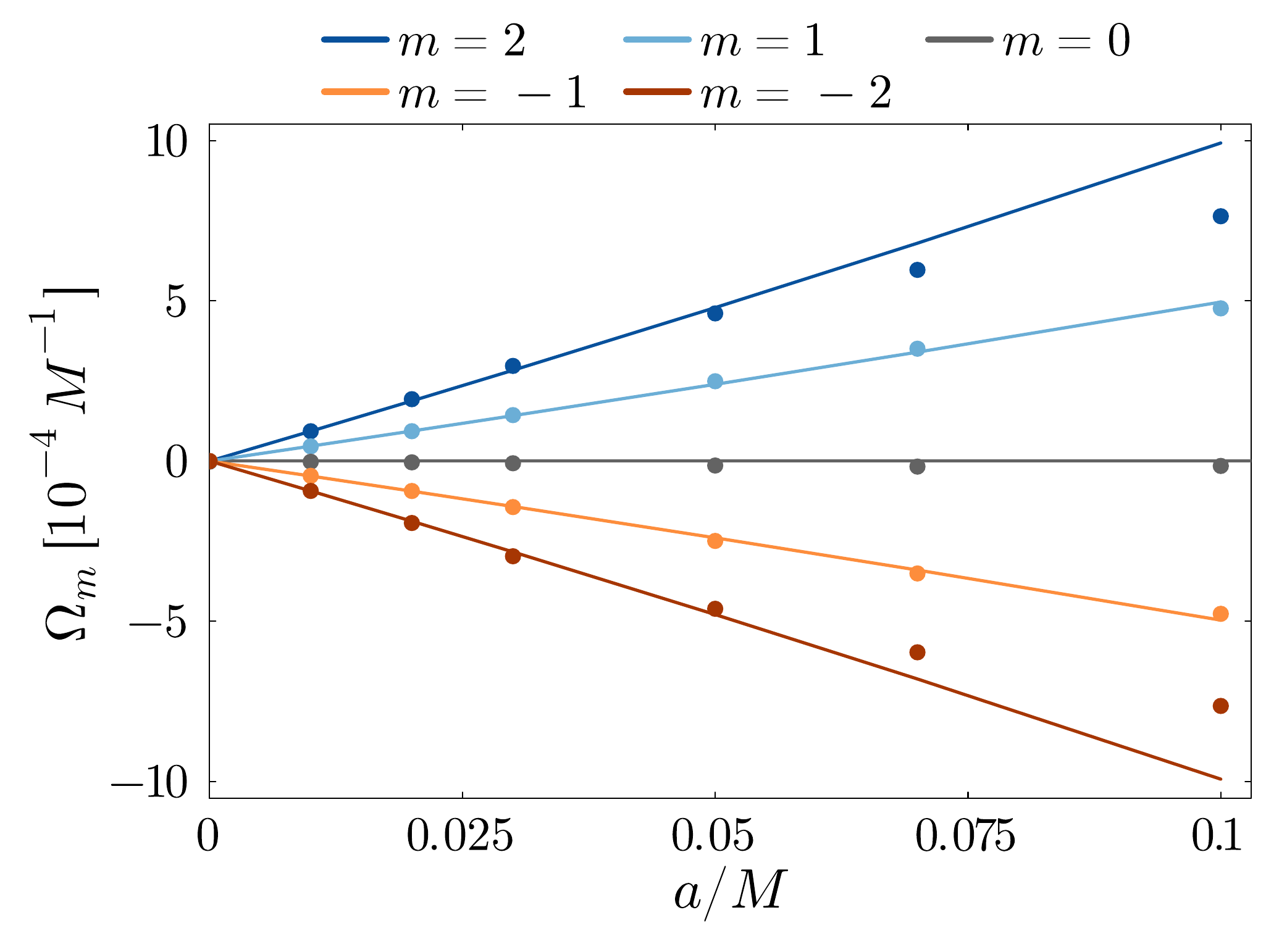}
    \caption{Tail precession frequencies $\Omega_m$ of the $\ell=2$ modes for \gls{ISSO} \glspl{ITP}. Points are averaged over $x$, and lines show Eq.~\eqref{eq:tail_zeeman} for $x=0.5$.}
    \label{fig:tail_zeeman}
\end{figure}

Figure~\ref{fig:tail_zeeman} shows the phase drift frequency $\Omega_m$ extracted from the numerical waveforms of \gls{ISSO} \glspl{ITP} at $u-u_{\rm LR}\geq300M$. The five $\ell=2$ modes split with $\Omega_m$ proportional to $m$, which is a Zeeman-like splitting. At $a=0$ all the drifts vanish, because $\Omega_\varphi^{\rm w}=\Omega_\theta^{\rm w}$. For small $a$, $\nu$ is small and the numerical drifts agree well with Eq.~\eqref{eq:tail_zeeman}. At these spins the prediction depends only weakly on $x$, so we average the numerical drifts over $x$, excluding the inclinations at which the mode amplitude is small.

As $a$ increases, $\Omega_{\rm node}^{\rm w}$ grows and the expansion requires higher-order corrections. The points therefore deviate from the linear relation. At a high spin, the drift no longer follows Eq.~\eqref{eq:tail_zeeman}, but the precession acts even more strongly on the tail. The phase then no longer drifts slowly and can change appreciably over the early tail. We derive Eq.~\eqref{eq:tail_zeeman} and describe how the drift is extracted in the \SM.

\lettersection{Conclusion} We have shown that the late-time tail of an \gls{ITP} into a Kerr \gls{BH} records the shape of the orbit. For \gls{ISCO} \glspl{ITP}, the contributions of the quasi-circular orbit cancel almost completely, so the tail is strongly suppressed. We derived its spin dependence analytically and tabulated its amplitude for these \glspl{ITP}. Resolving such a small tail requires a long and smooth turn-on of the source, which only the full \gls{ITP} trajectory allows. Eccentric \glspl{ITP} have much larger tails, which take over from the \glspl{QNM} earlier. Inclined \glspl{ITP} imprint the nodal precession on the early part of the tail as a Zeeman-like drift of its phase. A generic \gls{ITP} carries both features.

Together with the companion paper~\cite{CompanionPaper} and the companion letter~\cite{CompanionQNM}, this work completes the waveform modeling of generic \glspl{ITP} from the inspiral, through the transition and the plunge, to the ringdown, including both the \glspl{QNM} and the late-time tail. These works form a complete framework for waveform modeling, which allows us to probe the dynamics of a particle near a Kerr \gls{BH} and to test gravity. The framework extends directly to higher harmonics, multiple modes, and further physical effects. Combined with the tails found in \gls{NR} simulations of eccentric and head-on mergers~\cite{DeAmicis:2024eoy,Ma:2024hzq}, our results suggest that the late-time tail carries information on the orbit across mass ratios. Since the \glspl{QNM} and the tail overlap in the ringdown~\cite{Rao:2026aps}, precise \gls{QNM} modeling also requires precise tail modeling, which is an important direction for future work.

\hfill\begin{acknowledgments}
\emph{Acknowledgments}.---Y.Y. acknowledges support from the Leinweber Graduate Fellowship at Caltech and the use of Anthropic's Claude (Opus 5.5 and Fable 5.2) to assist with parts of the numerical analysis and code development.
R.~K.~L.~L. acknowledges the support by the Ministry of Education, Culture, Sports, Science and Technology and the Japan Society for the Promotion of Science.
D.W. is supported by the Japan Society for the Promotion of Science through the Overseas Research Fellowships program.
We thank Andrew Laeuger and Colin Weller for helpful discussions.
The computations presented here were conducted in the Resnick High Performance Computing Center, a facility supported by Resnick Sustainability Institute at the California Institute of Technology.
\end{acknowledgments}

\bibliography{BHPT}%

\clearpage
\glsresetall
\onecolumngrid
\begin{center}
{\large\bfseries Supplemental Material for ``Orbital Fingerprints in Late-time Tails''\par}
\vspace{10pt}
{\normalsize Yucheng Yin\,\orcidlink{0009-0000-1715-731X}$^{1,2}$, Rico K. L. Lo\,\orcidlink{0000-0003-1561-6716}$^{3}$, Daiki Watarai\,\orcidlink{0009-0002-7569-5823}$^{2,4}$, and Yanbei Chen\,\orcidlink{0000-0002-9730-9463}$^{2}$\par}
\vspace{6pt}
{\small\itshape
$^{1}$Leinweber Forum for Theoretical Physics, California Institute of Technology, Pasadena, CA 91125, USA\\
$^{2}$TAPIR, Walter Burke Institute for Theoretical Physics, California Institute of Technology, Pasadena, CA 91125, USA\\
$^{3}$Institute for Cosmic Ray Research, The University of Tokyo, Chiba 277-8582, Japan\\
$^{4}$Research Center for the Early Universe (RESCEU), Graduate School of Science, The University of Tokyo, Tokyo 113-0033, Japan\par}
\end{center}
\vspace{12pt}
\twocolumngrid

\setcounter{equation}{0}
\setcounter{figure}{0}
\setcounter{table}{0}
\setcounter{section}{0}
\renewcommand{\theequation}{S\arabic{equation}}
\renewcommand{\thefigure}{S\arabic{figure}}
\renewcommand{\thetable}{S\arabic{table}}
\renewcommand{\thesection}{S.\arabic{section}}
\renewcommand{\theHequation}{S\arabic{equation}}
\renewcommand{\theHfigure}{S\arabic{figure}}
\renewcommand{\theHtable}{S\arabic{table}}
\renewcommand{\theHsection}{S.\arabic{section}}
\setcounter{secnumdepth}{2}
\allowdisplaybreaks[4]
\glsaddall

Equation, figure, and table numbers without the prefix S refer to the Letter. We work in the \gls{BL} coordinates $(t,r,\theta,\varphi)$ around a Kerr \gls{BH} of mass $M$ and spin $a$. The outer and inner horizons are at $r_\pm\equiv M\pm\sqrt{M^2-a^2}$. The outer horizon rotates with the angular velocity $\Omega_{\rm H}\equiv a/(r_+^2+a^2)$ and has the surface gravity $\kappa\equiv(r_+-r_-)/[2(r_+^2+a^2)]$. We use the tortoise coordinate $\rs$, defined by $\diff\rs/\diff r=(r^2+a^2)/[(r-r_+)(r-r_-)]$, and the retarded time $u\equiv t-\rs$. A point particle of mass $\mu$ is at $(r_p,\theta_p,\varphi_p)$, which we write as functions of either the retarded time $u'$ of the emission or the Mino time $\lambda$, defined by $\diff\tau=(r_p^2+a^2\cos^2\theta_p)\,\diff\lambda$ with $\tau$ the proper time. Its specific energy and specific axial angular momentum are $\mathcal{E}$ and $\mathcal{L}_z$, respectively. As in the Letter, the eccentricity $e$ and the inclination $x=\cos\iota$ of the trajectory are defined on the separatrix. The particle crosses the \gls{LR} at the retarded time $u_{\rm LR}$. We write the spherical harmonics as $Y_{\ell m}(\theta)\,\e^{im\varphi}$, so that $Y_{\ell m}(\theta)$ denotes the polar part only, and likewise for the spin-weighted spherical harmonics ${}_{-2}Y_{\ell m}(\theta)$ and the \glspl{SWSH} ${}_{-2}S^{a\omega}_{\ell m}(\theta)$.

\section{Late-time tails of generic \acrshortpl{ITP}}
\label{sm:tails}

Here we derive Eqs.~\eqref{eq:tail_cut}--\eqref{eq:tail_history}.

\subsection{Frequency-domain waveform}

We compute the waveform at a large distance $r$ in the direction $(\theta,\varphi)$ as in the companion paper~\cite{CompanionPaper,Yin:2025kls} by solving the Teukolsky equation~\cite{Teukolsky:1973ha} in the frequency domain,
\begin{multline}\label{eq:waveform_infinity}
    h_+-ih_\times=-\frac{2}{r}\sum_{\ell m}\int_{-\infty}^{\infty}\diff\omega\,\frac{Z_{\ell m}(\omega)}{\omega^2}\\
    \times{}_{-2}S_{\ell m}^{a\omega}(\theta)\,\e^{-i\omega u+im\varphi},
\end{multline}
with
\begin{equation}\label{eq:Z_def}
    Z_{\ell m}(\omega)=\frac{\mathcal{I}_{\ell m}(\omega)}{2i\omega B^{\rm inc}_{\rm T}(\omega)}.
\end{equation}
Here $\mathcal{I}_{\ell m}$ is the convolution integral that encodes the \gls{ITP} trajectory of the point-particle source. The denominator is the rescaled Wronskian of the ``in'' and ``up'' radial Teukolsky bases. Far from the \gls{BH}, the ``in'' basis $R_{\ell m\omega}^{\rm in}(r)$ behaves as
\begin{equation}\label{eq:R_in}
    R^{\rm in}_{\ell m\omega}\simeq B^{\rm inc}_{\rm T}\,r^{-1}\e^{-i\omega\rs}+B^{\rm ref}_{\rm T}\,r^3\e^{i\omega\rs},\quad r\to\infty,
\end{equation}
which defines the incidence amplitude $B^{\rm inc}_{\rm T}$ and the reflection amplitude $B^{\rm ref}_{\rm T}$.

The $\ell m$ mode of Eq.~\eqref{eq:waveform_infinity} can be written as
\begin{equation}\label{eq:H_def}
    h_{\ell m}=\frac{\mu}{r}\e^{im\varphi}\int_{-\infty}^{\infty}\tilde{h}_{\ell m}(\omega){}_{-2}S^{a\omega}_{\ell m}(\theta)\,\e^{-i\omega u}\diff\omega,
\end{equation}
where
\begin{equation}\label{eq:h_tilde}
    \tilde h_{\ell m}(\omega)=-\frac{2Z_{\ell m}(\omega)}{\mu \omega^2}=\frac{i\,\mathcal{I}_{\ell m}(\omega)}{\mu \omega^3B^{\rm inc}_{\rm T}(\omega)}
\end{equation}
is the frequency-domain waveform. At late times only $\omega\to0$ contributes, where ${}_{-2}S^{a\omega}_{\ell m}$ reduces to ${}_{-2}Y_{\ell m}$. This gives the angular factor of the tail at late times.

\subsection{Branch-cut integral}

For $u>u_{\rm LR}$ the factor $\e^{-i\omega u}$ decays in the lower half of the complex $\omega$ plane, so we close the contour of Eq.~\eqref{eq:H_def} there~\cite{Leaver:1986gd,Andersson:1996cm,CompanionQNM}. The large arc gives the prompt response, and the zeros of $B^{\rm inc}_{\rm T}$ give the \glspl{QNM}. The function $\tilde h_{\ell m}$ also has a branch point at $\omega=0$. It comes from $B^{\rm inc}_{\rm T}$, which contains $\ln(-i\omega)$~\cite{Mano:1996vt,Casals:2016soq}. We put the cut on the \gls{NIA}, $\omega=-i\eta$ with $\eta>0$, so that the closed contour goes up along the right side of the cut, at $\omega=+0-i\eta$, and down along its left side, at $\omega=-0-i\eta$. On both sides $\diff\omega=-i\,\diff\eta$ and $\e^{-i\omega u}=\e^{-\eta u}$, so the two sides give
\begin{equation}\label{eq:cut_sides}
    i\int_0^\infty\left[\tilde h_{\ell m}(+0-i\eta)-\tilde h_{\ell m}(-0-i\eta)\right]\e^{-\eta u}\diff\eta.
\end{equation}

When isolating the integral along the real frequency axis using the residue theorem, the contribution from the two sides of the branch cut acquires an overall minus side. We therefore define the jump in Eq.~\eqref{eq:tail_cut} as
\begin{equation}\label{eq:cut_jump}
    \Delta\tilde h_{\ell m}(\eta)=\tilde h_{\ell m}(-0-i\eta)-\tilde h_{\ell m}(+0-i\eta).
\end{equation}

In the definition of $\tilde{h}_{\ell m}(\omega)$ in Eq.~\eqref{eq:h_tilde}, the integral $\mathcal{I}_{\ell m}(\omega)$ is smooth, but the $1/B_{\rm T}^{\rm inc}(\omega)$ factor contributes to the jump. Thus, we can simplify it to
\begin{equation}\label{eq:jump_B}
    \Delta\tilde h_{\ell m}(\eta)=\frac{\mathcal{I}_{\ell m}(-i\eta)}{\mu\,\eta^3}\, \left[ \frac{1}{B^{\rm inc}_{\rm T}(-0 - i\eta)} - \frac{1}{B^{\rm inc}_{\rm T}(+0 - i\eta)} \right].
\end{equation}
Numerically, we evaluate $\mathcal{I}_{\ell m}(-i\eta)$ with the source integral at $\omega=\delta-i\eta$, and the jump of $1/B^{\rm inc}_{\rm T}$ from $\omega=\pm\delta-i\eta$ with $\delta=10^{-8}\eta$ and $10^{-9}\eta$, extrapolated to $\delta\to0$. We evaluate these quantities with our \GSNCode\ and \GenericITP~\cite{GenericITP} packages.

\subsection{Tail amplitude}

As $u\to\infty$, the factor $\e^{-\eta u}$ in Eq.~\eqref{eq:tail_cut} selects contributions from small $\eta$. For $M|\omega|\ll1$, the frequency-domain waveform in Eq.~\eqref{eq:h_tilde} has the expansion~\cite{Blanchet:1992br,Mano:1996vt}
\begin{multline}\label{eq:low_freq}
    \tilde h_{\ell m}=(-i\omega)^\ell A_{\ell m}(\omega)\big[1-2M(-i\omega)\ln(-iM\omega)\\
    +\bigO(M^2\omega^2\ln^2 M\omega)\big],
\end{multline}
where $A_{\ell m}(\omega)$ is analytic at $\omega=0$. The factor $(-i\omega)^\ell$ reflects that the radiation of multipole order $\ell$ is the $\ell$th time derivative of the corresponding multipole moment of the source with the phase $\e^{-i\omega t}$. The logarithm describes the scattering of the outgoing wave off the $1/r$ potential. On the left and right sides of the cut, $-iM\omega=-M\eta\pm i0$, so $\ln(-iM\omega)=\ln(M\eta)\pm i\pi$ and jumps by $2\pi i$. With the other factors single-valued, the jump is given by
\begin{multline}\label{eq:jump_low}
    \Delta\tilde h_{\ell m}(\eta)=4\pi iM(-1)^\ell\,\eta^{\ell+1}A_{\ell m}(-i\eta)\\
    \times\left[1+\bigO(M\eta\ln M\eta)\right].
\end{multline}
Inserting the leading term of Eq.~\eqref{eq:jump_low} into Eq.~\eqref{eq:tail_cut}
\begin{figure}
    \centering
    \includegraphics[width=\columnwidth]{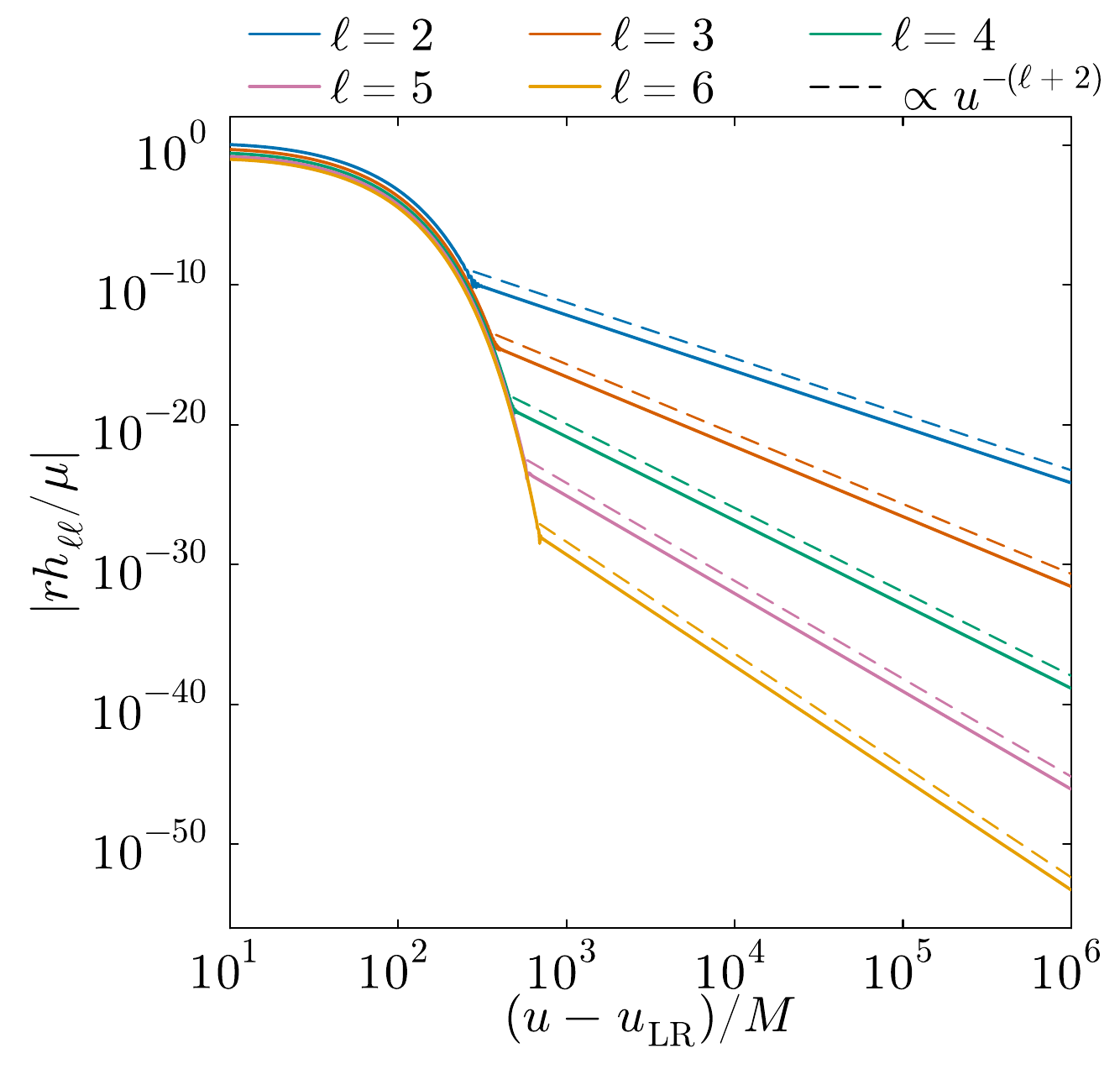}
    \caption{Waveforms $|rh_{\ell\ell}/\mu|$ of the \acrshort{ISCO} \acrshort{ITP} with $a=0.5M$ and $\mu/M=10^{-5}$ for $\ell=2,\dots,6$. The curves are the sum of the \acrshortpl{QNM} and the branch-cut integral of Eq.~\eqref{eq:tail_cut}. The dashed lines are $(u-u_{\rm LR})^{-(\ell+2)}$, shifted up by a factor of $8$.}
    \label{fig:higher_l}
\end{figure}
and using $\int_0^\infty\eta^{\ell+1}\e^{-\eta u}\diff\eta=(\ell+1)!/u^{\ell+2}$, we obtain at leading order in $1/u$
\begin{equation}\label{eq:tail_leading}
    \frac{r}{\mu}h_{\ell m}(u)\to4\pi M(-1)^{\ell+1}(\ell+1)!\,\frac{A_{\ell m}(0)}{u^{\ell+2}}.
\end{equation}
The higher orders of $\eta$ in $A_{\ell m}(-i\eta)$ and the subleading terms of Eq.~\eqref{eq:jump_low} contribute terms of order $u^{-(\ell+3)}\ln u$ and higher. The amplitude of the leading order tail given in Eq.~\eqref{eq:tail_amplitude_omega} is therefore given by
\begin{align}\label{eq:c_lm}
    c_{\ell m}&=\frac{4\pi(-1)^{\ell+1}(\ell+1)!}{M^{\ell+1}}A_{\ell m}(0)\notag\\
    &=\frac{i\,(\ell+1)!}{M^{\ell+2}}\lim_{\eta\to0}\frac{\Delta\tilde h_{\ell m}(\eta)}{\eta^{\ell+1}},
\end{align}
where the second line follows from Eq.~\eqref{eq:jump_low}. Since $A_{\ell m}(0)=\lim_{\omega\to0}\tilde h_{\ell m}/(-i\omega)^\ell$ by Eq.~\eqref{eq:low_freq}, the first line is identical to Eq.~\eqref{eq:tail_amplitude_omega}. A shift of the time origin changes $u^{-(\ell+2)}$ only at the subleading order, so $u$ can be replaced by $u-u_{\rm LR}$, which gives Eq.~\eqref{eq:tail_amplitude} for $\ell=m=2$.
Figure~\ref{fig:higher_l} confirms the $(u-u_{\rm LR})^{-(\ell+2)}$ decay numerically up to $\ell=6$.

\subsection{Zero-frequency limit}

For $\ell=2$, the limit in Eq.~\eqref{eq:tail_amplitude_omega} can be further simplified. The idea is to evaluate $\mathcal{I}_{2m}$ and $B^{\rm inc}_{\rm T}$ separately as $\omega\to0$. The particle stays at a finite distance so we have $\omega r\ll1$, and the ``in'' solution $R_{\ell m\omega}^{\rm in}$ approaches the static solution which takes the form of
\begin{align}\label{eq:R_static}
    R_0&=(r-r_+)^2(r-r_-)^2\,\e^{imr_\#},\notag\\
    r_\#&=\frac{a}{r_+-r_-}\ln\frac{r-r_+}{r-r_-}.
\end{align}

The source integral then becomes $\mathcal{I}_{2m}(0)$, evaluated with $R_0$. We normalize $R^{\rm in}_{\ell m\omega}$ such that it reduces to $R_0$ as $\omega\to0$.  With this normalization, the low-frequency limit of the \gls{MST} solution~\cite{Mano:1996vt,Sasaki:2003xr} gives the incidence amplitude of the $\ell=2$ mode by
\begin{equation}\label{eq:Binc_lowfreq}
    B^{\rm inc}_{\rm T}\to\frac{15i}{4\omega^5}.
\end{equation}
Equation~\eqref{eq:h_tilde} then gives $\tilde h_{2m}\to(4/15)\,\omega^2\,\mathcal{I}_{2m}(0)/\mu$, so that $\tilde h_{2m}/(-i\omega)^2\to-(4/15)\,\mathcal{I}_{2m}(0)/\mu$, and Eq.~\eqref{eq:tail_amplitude_omega} becomes
\begin{equation}\label{eq:c2m_static}
    c_{2m}=\frac{32\pi}{5M^3}\,\frac{\mathcal{I}_{2m}(0)}{\mu}.
\end{equation}

\subsection{Tail amplitude from the orbital history}

To connect the tail with the motion of the particle, we write the amplitude $A_{\ell m}$ as a multipole moment in the time domain as
\begin{equation}\label{eq:Q_def}
    Q_{\ell m}(u)=\mu\int A_{\ell m}(\omega)\,\e^{-i\omega u}\diff\omega.
\end{equation}
Since $(-i\omega)^\ell$ corresponds to $\diff^\ell/\diff u^\ell$, the leading term of Eq.~\eqref{eq:low_freq} gives $rh_{\ell m}=\diff^\ell Q_{\ell m}/\diff u^\ell$. Inverting Eq.~\eqref{eq:Q_def} on the cut gives
\begin{equation}\label{eq:A_inverse}
    A_{\ell m}(-i\eta)=\frac{1}{2\pi\mu}\int Q_{\ell m}(u')\,\e^{\eta u'}\diff u'.
\end{equation}
Inserting Eqs.~\eqref{eq:A_inverse} and \eqref{eq:jump_low} into Eq.~\eqref{eq:tail_cut} and carrying out the integral over $\eta$ first, we obtain
\begin{equation}\label{eq:tail_kernel}
    rh^{\rm tail}_{\ell m}(u)=2M(-1)^{\ell+1}(\ell+1)!\int_{-\infty}^{u}\frac{Q_{\ell m}(u')}{(u-u')^{\ell+2}}\diff u',
\end{equation}
which is the hereditary tail of the post-Newtonian theory~\cite{Blanchet:1987wq,Blanchet:1992br}. The integral over $\eta$ converges only for $u'<u$. Near $u'=u$ the low-frequency expansion no longer holds, so Eq.~\eqref{eq:tail_kernel} describes the contribution of the source well before $u$, with $u-u'\gg M$. As $u\to\infty$ the weight becomes $u^{-(\ell+2)}$ for all $u'$, that gives
\begin{equation}\label{eq:c_moment}
    c_{\ell m}=\frac{2(-1)^{\ell+1}(\ell+1)!}{\mu M^{\ell+1}}\int Q_{\ell m}(u')\diff u',
\end{equation}
which is the same as Eq.~\eqref{eq:c_lm} from the $\eta\to 0$ limit of Eq.~\eqref{eq:A_inverse}, $\int Q_{\ell m}\diff u'=2\pi\mu A_{\ell m}(0)$. For a point particle in the weak field, $Q_{2m}$ is the mass quadrupole moment,
\begin{equation}\label{eq:Q2m}
    Q_{2m}=\frac{8\pi\sqrt{6}}{15}\,\mu\,r_p^2\,Y_{2m}(\theta_p)\,\e^{-im\varphi_p}.
\end{equation}
For a circular equatorial orbit with an orbital frequency $\Omega$, it gives $rh_{22}=-8\sqrt{\pi/5}\,\mu r_p^2\Omega^2\e^{-2i\varphi_p}$, the quadrupole formula. Inserting Eq.~\eqref{eq:Q2m} into Eq.~\eqref{eq:tail_kernel} gives Eq.~\eqref{eq:tail_history}.

\section{Spin dependence of the \acrshort{ISCO} tail}
\label{sm:spin}

Here we derive Eq.~\eqref{eq:isco_tail_spin}.

\subsection{Critical geodesic}

As $\mu\to0$, the transition from inspiral to plunge becomes infinitely slow, and the \gls{ISCO} \gls{ITP} approaches the critical geodesic. This geodesic leaves the \gls{ISCO} radius $r_{\rm I}$ in the infinite past with the $\mathcal{E}$ and $\mathcal{L}_z$ of the \gls{ISCO}. From Eq.~\eqref{eq:c2m_static}, the tail amplitude requires only the static source integral $\mathcal{I}_{22}(0)$ along this geodesic. 

We consider the equatorial plunging geodesic with the energy and angular momentum of the \gls{ISCO}. It asymptotes to the \gls{ISCO} in the past and falls into the horizon. Since $r_{\rm I}$ is a triple root of the radial potential~\cite{Mummery:2022ana,Dyson:2023fws}, the radial equation in Mino time reads
\begin{equation}\label{eq:critical_geodesic}
    \left(\frac{\diff r_p}{\diff\lambda}\right)^2=(1-\mathcal{E}^2)\,r_p\,(r_{\rm I}-r_p)^3.
\end{equation}
To simplify the radial equation of motion, we introduce the substitution
\begin{equation}\label{eq:z_def}
    z=\sqrt{\frac{r_p}{r_{\rm I}-r_p}},\qquad z_\pm=\sqrt{\frac{r_\pm}{r_{\rm I}-r_\pm}},
\end{equation}
so that $r_p=r_{\rm I}z^2/(1+z^2)$ and the right hand side of Eq.~\eqref{eq:critical_geodesic} becomes $(1-\mathcal{E}^2)\,r_{\rm I}^4z^2/(1+z^2)^4$. The \gls{ISCO} lies at $z\to\infty$ and the horizon at $z=z_+$. Since $\diff r_p/\diff\lambda<0$,
\begin{equation}\label{eq:mino_z}
    \diff\lambda=-\frac{2\,\diff z}{\sqrt{1-\mathcal{E}^2}\,r_{\rm I}}.
\end{equation}
The Mino time is linear in $z$, and $r_p$ and $\diff r_p/\diff\lambda$ become rational functions of $z$.

For the equatorial geodesic, inserting $R_0$ and ${}_{-2}Y_{22}$ into the point-particle source of the Teukolsky equation~\cite{Sasaki:2003xr} gives
\begin{equation}\label{eq:I22_static}
    \mathcal{I}_{22}(0)=\sqrt{\frac{5}{16\pi}}\,\mu\int\mathcal{G}\,\e^{i\Theta}\diff\lambda,
\end{equation}
with the phase $\Theta=-m\,[\varphi_p-r_\#(r_p)]$ and the amplitude
\begin{align}\label{eq:U_source}
    \mathcal{G}={}&-\frac{3r_p+2ia}{r_p}\,\mathcal{P}^2\notag\\
    &-4i(a\mathcal{E}-\mathcal{L}_z)\Big(\frac{r_p^2-a^2}{r_p}+2ia\Big)\mathcal{P}\notag\\
    &+(a\mathcal{E}-\mathcal{L}_z)^2\Big[r_p^2-2M^2-5a^2\notag\\
    &\qquad+2ia\,(2r_p-M)+\frac{2a^2(M-ia)}{r_p}\Big],\notag\\
    \mathcal{P}={}&\mathcal{E}(r_p^2+a^2)-a\mathcal{L}_z+\frac{\diff r_p}{\diff\lambda}.
\end{align}
The phase components satisfy
\begin{align}\label{eq:phi_rsharp}
    \frac{\diff\varphi_p}{\diff\lambda}&=\frac{a\,[\mathcal{E}(r_p^2+a^2)-a\mathcal{L}_z]}{(r_p-r_+)(r_p-r_-)}+\mathcal{L}_z-a\mathcal{E},\notag\\
    \frac{\diff r_\#}{\diff\lambda}&=\frac{a}{(r_p-r_+)(r_p-r_-)}\,\frac{\diff r_p}{\diff\lambda}.
\end{align}

Changing the variable to $z$ with Eq.~\eqref{eq:mino_z}, we find $\diff\Theta/\diff z=y\,\psi'(z)$, with
\begin{equation}\label{eq:y_def}
    y=\frac{m\Omega_{\rm H}}{\kappa}=\frac{2am}{r_+-r_-}
\end{equation}
and
\begin{equation}\label{eq:psi_prime}
    \psi'(z)=\frac{1}{z_+}+\frac{1}{z_-}+\frac{1}{z-z_+}-\frac{1}{z+z_-}.
\end{equation}
With the origin of $\varphi_p$ chosen such that the integration constant vanishes, we obtain $\Theta=y\,\psi(z)$ with
\begin{equation}\label{eq:phase_closed}
    \psi(z)=\Big(\frac{1}{z_+}+\frac{1}{z_-}\Big)(z-z_+)+\ln\frac{z-z_+}{z+z_-}.
\end{equation}
The first term dominates as $z\to\infty$. It is the orbital phase near the \gls{ISCO} and grows linearly in the Mino time. The second term diverges at $z=z_+$. It describes the winding of the phase near the horizon. We insert Eqs.~\eqref{eq:mino_z} and \eqref{eq:I22_static} into Eq.~\eqref{eq:c2m_static} and reverse the direction of integration. This gives
\begin{equation}\label{eq:c22_integral}
    c_{22}^{\rm ISCO}=\frac{16\sqrt{\pi/5}}{M^3\sqrt{1-\mathcal{E}^2}\,r_{\rm I}}\int_{z_+}^\infty\mathcal{G}\,\e^{iy\psi(z)}\diff z.
\end{equation}
The function $\mathcal{G}$ defined in Eq.~\eqref{eq:U_source} is rational in $z$, so the integrand contains only elementary functions.
\begin{figure}
    \centering
    \includegraphics[width=\columnwidth]{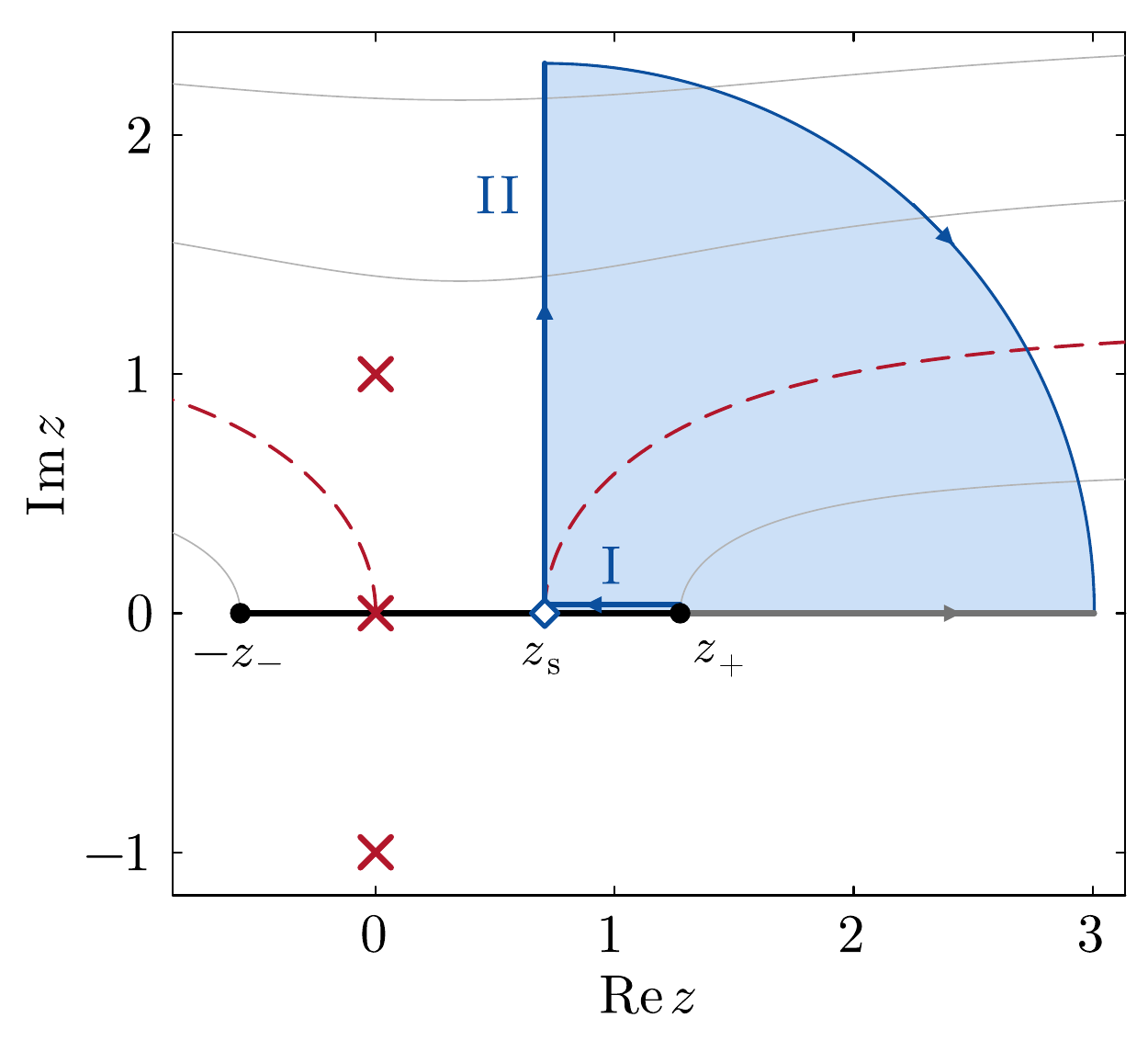}
    \caption{Integrand of Eq.~\eqref{eq:c22_integral} in the complex $z$ plane for the \acrshort{ISCO} \acrshort{ITP} with $a=0.9M$. The black line is the cut of $\psi$, with dots at the branch points, and the crosses are the poles of $\mathcal{G}$. The original path (gray), the arc $|z-z_{\rm s}|=R$, and the contour $\mathcal{C}={\rm I}+{\rm II}$ (blue) enclose the shaded sector, which contains no singularity. The arc does not contribute as $R\to\infty$. The diamond marks $z_{\rm s}$.}
    \label{fig:contour}
\end{figure}
The integrand does not decay as $z\to\infty$. It keeps oscillating because the motion near the \gls{ISCO} lasts forever in the $\mu\to 0$ limit. We therefore rotate the contour into $\mathrm{Im}\,z>0$. There $\mathrm{Im}\,\psi$ grows linearly and the integrand decays exponentially. This rotation is equivalent to a smooth turn-on of the source in the infinite past.

\begin{figure*}[htpb!]
    \centering
    \includegraphics[width=\textwidth]{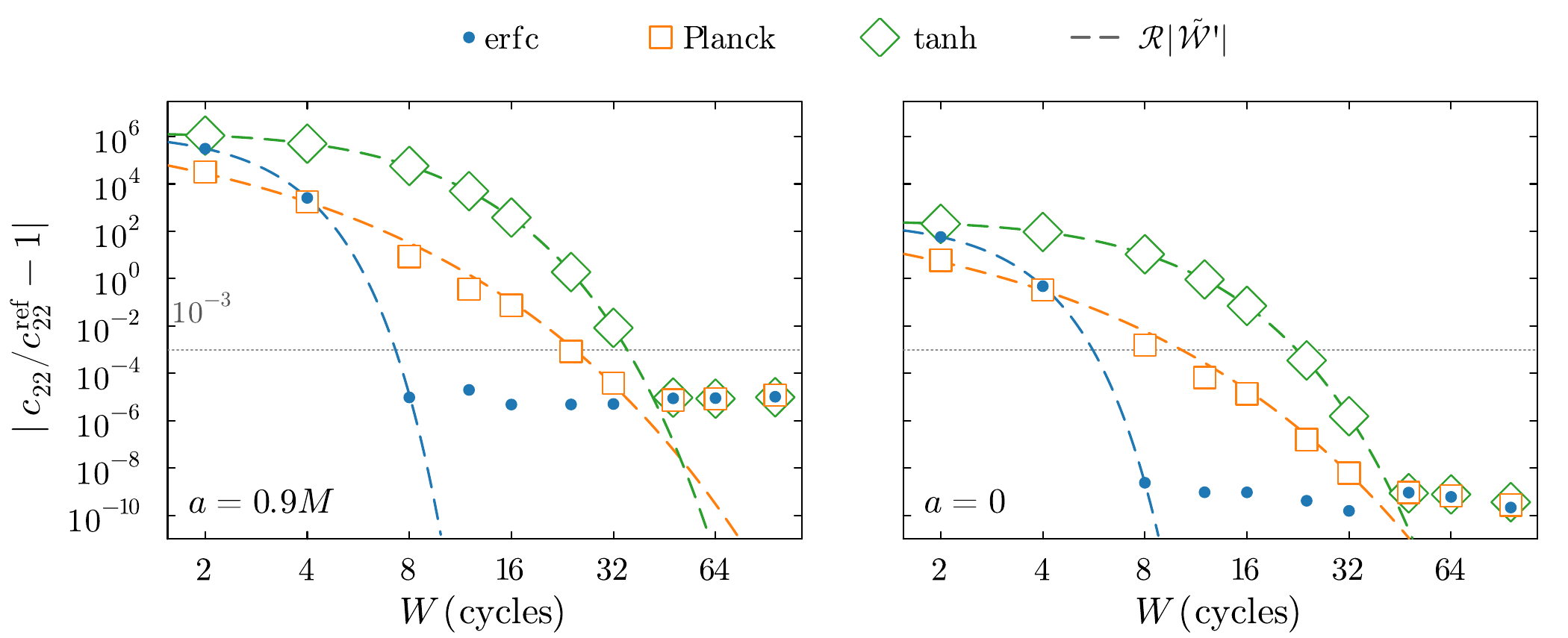}
    \caption{Relative error of $c_{22}$ (markers) against the turn-on duration $W$ for three window functions, for the \acrshort{ISCO} \acrshortpl{ITP} with $a=0.9M$ (left) and $a=0$ (right), respectively, with $N=W+64$. Dashed curves show $\mathcal{R}\,|\tilde{\mathcal{W}}'|$ from Eq.~\eqref{eq:window_spectra}. The dotted line marks $10^{-3}$.}
    \label{fig:window_shapes}
\end{figure*}

\subsection{The factor $\e^{-\pi y}$}

From Eq.~\eqref{eq:c22_integral} we cannot see the spin dependence of $c_{22}^{\rm ISCO}(a)$. On the original path $z>z_+$, $\psi$ is always real and $|\e^{iy\psi}|=1$. The integrand is infinitely oscillatory, and the small value of $c_{22}^{\rm ISCO}$ at large $y$ arises only from the cancellation of its oscillations. To make the suppression explicit, we move the contour off the real axis, as shown in Fig.~\ref{fig:contour}. Then the integrand behaves as $|\e^{iy\psi}|=\e^{-y\,\mathrm{Im}\,\psi}$, where
\begin{equation}\label{eq:im_psi_general}
    \mathrm{Im}\,\psi=\Big(\frac{1}{z_+}+\frac{1}{z_-}\Big)\mathrm{Im}\,z+\arg(z-z_+)-\arg(z+z_-).
\end{equation}

We expect $\mathrm{Im}\,\psi>0$ so that the integrand decays exponentially. The first term in Eq.~\eqref{eq:im_psi_general} favors deforming the integration contour into the upper half-plane. The last two terms in Eq.~\eqref{eq:im_psi_general} give the angle under which the segment $-z_-\le z\le z_+$ is seen from $z$. This angle lies between $0$ and $\pi$. Since every contour starts at $z_+$, we can choose a proper direction to maximize the decay speed. If it leaves $z_+$ at an angle $\vartheta$ to the real axis, then $\mathrm{Im}\,\psi\to\vartheta\le\pi$ near its start. On any contour, the integrand therefore reaches at least $\e^{-\pi y}$ in modulus somewhere. The best possible contour keeps $\mathrm{Im}\,\psi\ge\pi$ everywhere, and then $\e^{-\pi y}$ factors out of the integral. We now construct that contour.

The logarithm in $\psi$ has branch points at $z=z_+$ and $z=-z_-$. We place its cut on the segment between them. Just above the cut, $\arg(z-z_+)=\pi$ and $\arg(z+z_-)=0$, so
\begin{equation}\label{eq:psi_cut}
    \psi(x+i0)=\Big(\frac{1}{z_+}+\frac{1}{z_-}\Big)(x-z_+)+\ln\frac{z_+-x}{x+z_-}+i\pi.
\end{equation}
The upper bank of the cut thus has $\mathrm{Im}\,\psi=\pi$ exactly, which is the largest angle allowed near $z_+$. The lower bank has $\mathrm{Im}\,\psi=-\pi$ and would amplify the integrand by $\e^{\pi y}$. We therefore choose the contour that starts along the upper bank, which is leg I in Fig.~\ref{fig:contour}.

The upper bank ends at $-z_-$, so the contour must leave the real axis at some point $x$ of the cut. However, we want to keep $\mathrm{Im}\,\psi\ge\pi$ after leaving the cut. To achieve this, we perturb $z$ upward by a small step $\zeta$, which changes $\mathrm{Im}\,\psi$ by $\zeta\,\psi'(x)$. Equation~\eqref{eq:psi_prime} can be written as
\begin{equation}\label{eq:psi_prime_factor}
    \psi'(z)=\Big(\frac{1}{z_+}+\frac{1}{z_-}\Big)\frac{z\,(z-z_{\rm s})}{(z-z_+)(z+z_-)},
\end{equation}
where $z_{\rm s}=z_+-z_-=1/\sqrt{2}$. On the cut, the denominator is negative. We want $\psi'(x)>0$, which gives $0<z<z_s$. Therefore, along leg I, $z_{\rm s}$ is the first point at which the contour can leave the cut without losing the bound $\mathrm{Im}\,\psi\ge\pi$. The contour then runs vertically upward from $z_{\rm s}$, which gives leg II. We write $\mathcal{C}={\rm I}+{\rm II}$.

The original path and $\mathcal{C}$ are joined by the arc $|z-z_{\rm s}|=R\to\infty$ in Fig.~\ref{fig:contour}. They enclose the shaded sector $\mathrm{Re}\,z>z_{\rm s}$, $\mathrm{Im}\,z>0$. The integrand has poles at $z=0$, where $r_p=0$, and at $z=\pm i$, where $r_p\to\infty$. These poles lie outside of the closed sector and do not contribute to the integral. We define Eq.~\eqref{eq:c22_integral} with the factor $\e^{-\epsilon(z-z_+)}$ and take $\epsilon\to0^+$ after deforming the contour. This factor represents the smooth turn-on of the source in the infinite past. At fixed $\epsilon$ the arc vanishes as $R\to\infty$. The integrals along the original path and along $\mathcal{C}$ are therefore equal.

On leg II, $z=z_{\rm s}+i\zeta$ with $\zeta>0$. The choice of $z_{\rm s}$ gives $z-z_+=-z_-+i\zeta$ and $z+z_-=z_++i\zeta$, so Eq.~\eqref{eq:im_psi_general} becomes
\begin{align}\label{eq:im_psi}
    \mathrm{Im}\,\psi&=\pi+\Big(\frac{1}{z_+}+\frac{1}{z_-}\Big)\zeta\notag\\
    &\quad-\arctan\frac{\zeta}{z_+}-\arctan\frac{\zeta}{z_-}\ge\pi,
\end{align}
since $\arctan x\le x$. Equality holds only at $\zeta=0$. Together with leg I, $|\e^{iy\psi}|\le \e^{-\pi y}$ on all of $\mathcal{C}$. Factoring out $\e^{-\pi y}$, we obtain Eq.~\eqref{eq:isco_tail_spin} with
\begin{equation}\label{eq:c22_K}
    \mathcal{K}(a)=\frac{16\sqrt{\pi/5}}{M^3\sqrt{1-\mathcal{E}^2}\,r_{\rm I}}\int_{\mathcal{C}}\mathcal{G}\,\e^{iy[\psi(z)-i\pi]}\diff z,
\end{equation}
where $|\e^{iy(\psi-i\pi)}|\le1$ on $\mathcal{C}$. The remaining integral has no exponentially small factor, so $\mathcal{K}$ varies slowly with $a$. 

The factor $\e^{-\pi y}$ can also be interpreted physically. Near the horizon, $z-z_+\propto \e^{-\kappa u'}$, so $\e^{iy\psi}\propto(z-z_+)^{iy}\propto \e^{-im\Omega_{\rm H}u'}$, which is the phase of the particle corotating with the horizon. Leg I starts with a half turn around the branch point $z_+$. This half turn is the shift $u'\to u'-i\pi/\kappa$, which multiplies $\e^{-im\Omega_{\rm H}u'}$ by $\e^{-\pi y}$. For $a=0$, $z_-\to0$ and $y\to0$ with $y/z_-\to m\sqrt{2r_{\rm I}/M}$. Then $y\psi\to(y/z_-)(z-z_+)$, the logarithm and its cut disappear, and $z_{\rm s}=z_+$, so leg I shrinks to a point and $\mathcal{C}$ is the vertical line from $z_+$. As a result, $\mathcal{K}(0)=c_{22}^{\rm ISCO}(0)$.

\section{Window function and convergence of the \acrshort{ISCO} tail}
\label{sm:window}

\subsection{Window function and turn-on}

Following the companion paper~\cite{CompanionPaper}, we multiply the source by a window function $\mathcal{W}$ that rises from $0$ to $1$. We denote $N$ as the number of orbital cycles before the separatrix crossing included in the source, and $W$ as the number of cycles over which $\mathcal{W}$ rises, respectively. To see how the window affects the tail, we use Eq.~\eqref{eq:c_moment}, in which the window enters $c_{\ell m}$ through $\int\mathcal{W}\,Q_{\ell m}\diff u'$. During the inspiral, $Q_{\ell m}\propto \e^{-i\omega_{\rm s}u'}$ with $\omega_{\rm s}=m\Omega_\varphi$, where $\Omega_\varphi$ is the \gls{ISCO} azimuthal frequency. Using integration by parts, with $\mathcal{W}=0$ before the turn-on, we split $\int\mathcal{W}\,\e^{-i\omega_{\rm s}u'}\diff u'$ into a boundary term after the turn-on, where $\mathcal{W}=1$ and the integrand joins the rest of the trajectory, and the contribution of the turn-on
\begin{equation}\label{eq:window_term}
    \frac{1}{i\omega_{\rm s}}\int\frac{\diff\mathcal{W}}{\diff u'}\,\e^{-i\omega_{\rm s}u'}\diff u'\equiv\frac{\e^{-i\omega_{\rm s}u_{\rm c}}}{i\omega_{\rm s}}\,\tilde{\mathcal{W}}'(\omega_{\rm s}),
\end{equation}
where $u_{\rm c}$ is the center of the window. A Heaviside step window has $\diff\mathcal{W}/\diff u'=\delta(u'-u_{\rm c})$ and gives $|\tilde{\mathcal{W}}'|=1$. We denote $\mathcal{R}$ as the ratio of the resulting artificial tail to the physical one. Since Eq.~\eqref{eq:window_term} is linear in $\tilde{\mathcal{W}}'$, a smooth window gives a relative error $\mathcal{R}\,|\tilde{\mathcal{W}}'(\omega_{\rm s})|$ in $c_{\ell m}$. A long and smooth window makes $|\tilde{\mathcal{W}}'(\omega_{\rm s})|$ small, because $\diff\mathcal{W}/\diff u'$ varies slowly compared with the orbital phase.

We compare three window functions that rise over the same duration $T$. With $\tau=(u'-u_{\rm c})/T$, they are $0$ for $\tau<-1/2$ and $1$ for $\tau>1/2$.
For $|\tau|<1/2$,
\begin{align}\label{eq:window_functions}
    \mathcal{W}_{\rm erfc}&=\tfrac12\,\mathrm{erfc}(-9.95\,\tau),\notag\\
    \mathcal{W}_{\tanh}&=\tfrac12\left[1+\tanh(27.6\,\tau)\right],\notag\\
    \mathcal{W}_{\rm Planck}&=\left[1+\exp\left(\frac{2}{1+2\tau}-\frac{2}{1-2\tau}\right)\right]^{-1}.
\end{align}
We choose the slopes $9.95$ and $27.6$ in the first two windows so that they rise from $10^{-12}$ ($\tau=-1/2$) to $1-10^{-12}$ ($\tau=1/2$). Their jumps of $10^{-12}$ at $|\tau|=1/2$ contribute at most $10^{-12}\mathcal{R}$ to the relative error. The third is the Planck taper~\cite{McKechan:2010kp}, which is smooth at $|\tau|=1/2$. The derivatives of the first two are a Gaussian and a $\cosh^{-2}$ profile, respectively, whose Fourier transforms give
\begin{align}\label{eq:window_spectra}
    |\tilde{\mathcal{W}}'_{\rm erfc}|&=\exp\left[-\left(\frac{\omega_{\rm s}T}{19.9}\right)^2\right],\notag\\
    |\tilde{\mathcal{W}}'_{\tanh}|&=\frac{\pi\omega_{\rm s}T/55.3}{\sinh(\pi\omega_{\rm s}T/55.3)},\notag\\
    |\tilde{\mathcal{W}}'_{\rm Planck}|&\lesssim9.64\,(\omega_{\rm s}T)^{1/4}\e^{-\sqrt{2\omega_{\rm s}T}},
\end{align}
with $\omega_{\rm s}T=2\pi mW$.

Figure~\ref{fig:window_shapes} compares the three windows for the \gls{ISCO} \glspl{ITP} with $a=0.9M$ and $a=0$ at $\mu/M=10^{-5}$. A Heaviside step turn-on gives $\mathcal{R}\simeq1.5\times10^6$ for $a=0.9M$ and $\mathcal{R}\simeq2.8\times10^2$ for $a=0$. All three windows follow the estimate $\mathcal{R}\,|\tilde{\mathcal{W}}'|$ and converge to the same $c_{22}$, down to the numerical floor of $10^{-5}$ for $a=0.9M$ and $10^{-9}$ for $a=0$, respectively.
The relative error falls below $10^{-3}$ for $W\ge8$, $24$, and $48$ with the erfc, Planck, and $\tanh$ windows, respetively, for $a=0.9M$, and for $W\ge8$, $12$, and $24$, respectively, for $a=0$. The \gls{ISCO} \gls{ITP} in Fig.~\ref{fig:PlungeWaveforms} uses $N=64$ and an erfc turn-on over the first tenth of the history in Mino time, about seven cycles. Its asymptotic value agrees with Table~\ref{tab:isco_tail_catalog} to $0.2\%$. The difference comes from the finite mass ratio $\mu/M=10^{-5}$ and the finite turn-on.

\subsection{Convergence of the \gls{ISCO} tail}

We evaluate $c_{22}$ of the \gls{ISCO} \glspl{ITP} in three ways, two from the numerical waveforms and one independent of them.
\begin{enumerate}
    \item The zero-frequency limit of Eq.~\eqref{eq:tail_amplitude_omega}. We take it on the real axis at $M|\omega|=10^{-6}$ and $2\times10^{-6}$, divide out the bracket of Eq.~\eqref{eq:low_freq}, and extrapolate to $\omega\to0$.
    \item The limit of the jump in Eq.~\eqref{eq:c_lm}. We take it at $M\eta=4\times10^{-8}$ and $10^{-7}$ and extrapolate to $\eta\to0$.
    \item The integral of Eq.~\eqref{eq:c22_integral} along the critical geodesic. It holds for $\mu\to0$ and is independent of the waveform calculation.
\end{enumerate}

The first two methods use the erfc window and are computed for $\mu/M$ from $10^{-4}$ to $10^{-8}$. They converge in the number of orbital cycles $N$ and in the window length $W$, and at each mass ratio they agree with each other to better than $10^{-6}$. For $a\le0.7M$, the finite-mass-ratio correction is consistent with a correction $\propto(\mu/M)^{4/5}$, as motivated by the scaling of the transition from inspiral to plunge~\cite{Ori:2000zn}, and the values extrapolated to $\mu\to0$ agree with the third method to $4\times10^{-7}$. For $a=0.8M$ and $0.9M$, the values at the smallest mass ratio agree with the third method within the double-precision error of the waveforms. Table~\ref{tab:isco_tail_catalog} lists the values of Eq.~\eqref{eq:c22_integral}. They can serve as a benchmark for tail calculations of \glspl{ITP}.

\section{Eccentric and inclined \acrshortpl{ITP}}
\label{sm:eccentric}

\subsection{Eccentric \acrshortpl{ITP}}

Over many orbits, the weight $(u-u')^{-4}$ in Eq.~\eqref{eq:tail_history} varies slowly compared with the orbital motion. The inspiral thus contributes to the tail only through the time average of $r_p^2\e^{-2i\varphi_p}$ over one radial period. For a Keplerian orbit with a semi-latus rectum $p$ and an eccentricity $e$, we place the pericenter at $\varphi_p=0$ and use the eccentric anomaly $\xi$, which gives
\begin{align}\label{eq:kepler_orbit}
    r_p\cos\varphi_p&=\frac{p\,(\cos\xi-e)}{1-e^2},\notag\\
    r_p\sin\varphi_p&=\frac{p\,\sin\xi}{\sqrt{1-e^2}}.
\end{align}

Kepler's equation gives $\diff u'\propto(1-e\cos\xi)\,\diff\xi$, so the time average is $\langle f\rangle=(2\pi)^{-1}\int_0^{2\pi}f\,(1-e\cos\xi)\,\diff\xi$. Over $0\le\xi<2\pi$, $\cos^2\xi$ and $\sin^2\xi$ integrate to $\pi$, and odd powers of $\cos\xi$ integrate to zero. We obtain
\begin{align}\label{eq:kepler_moments}
    \left\langle r_p^2\cos^2\varphi_p\right\rangle&=\frac{p^2(1+4e^2)}{2(1-e^2)^2},\notag\\
    \left\langle r_p^2\sin^2\varphi_p\right\rangle&=\frac{p^2}{2(1-e^2)},
\end{align}
and $\langle r_p^2\sin\varphi_p\cos\varphi_p\rangle=0$ because the integrand is odd in $\xi$. Since $r_p^2\e^{-2i\varphi_p}=r_p^2(\cos^2\varphi_p-\sin^2\varphi_p)-2ir_p^2\sin\varphi_p\cos\varphi_p$, the difference of the two lines of Eq.~\eqref{eq:kepler_moments} gives Eq.~\eqref{eq:kepler_average}. For $e=0$ the two lines are equal, and the average vanishes.

We then define the takeover time $u_{\rm tail}$ in Fig.~\ref{fig:tail_onset} as the first time after the \gls{LR} crossing at which
\begin{equation}\label{eq:takeover}
    \big|h^{\rm tail}_{22}(u_{\rm tail})\big|=\big|h^{\rm QNM}_{22}(u_{\rm tail})\big|.
\end{equation}
Here $h^{\rm tail}_{22}$ is given by Eq.~\eqref{eq:tail_cut}, and $h^{\rm QNM}_{22}$ is the $(2,2)$ \gls{QNM} sum of the companion letter~\cite{CompanionQNM} with overtones $n\le3$ and mirror modes $n\le1$, both without the angular factor. The grid covers $0\le a/M\le0.9$ in steps of $0.1$ and $0\le e\le0.9$. The eccentric \glspl{ITP} have the plunge parameter $U_a=0.5$ in the notation of Ref.~\cite{CompanionPaper}, and $\chi_a$ plays no role for equatorial orbits. The source is turned on with an erfc window over six radial periods that ends two apocenters before the anchor~\cite{CompanionPaper}. A longer window changes $u_{\rm tail}$ by less than $0.2M$. This agrees with the analysis in Sec.~\ref{sm:window}. For eccentric \glspl{ITP} the physical tail is large, so the residual tail from the turn-on stays well below it.

\subsection{Inclined \acrshortpl{ITP}}

Before the plunge, the orbit of an \gls{ISSO} \gls{ITP} is nearly spherical. Its plane precesses at the nodal frequency $\Omega^{\rm w}_{\rm node}$. Over one orbit, the particle traces a ring of nearly constant radius inclined by $\iota$. The normal of the ring points to the polar angle $\iota$, and its azimuth advances as $\Omega^{\rm w}_{\rm node}u'$. By the addition theorem of spherical harmonics, the average of $Y_{2m}(\theta_p)\e^{-im\varphi_p}$ over the ring equals $P_2(0)$ times the same harmonic evaluated at the normal, where $P_2$ is the Legendre polynomial. With $Y_{2m}(\iota)\propto d^{\,2}_{m0}(\iota)$, where $d^{\,2}_{m0}$ is the Wigner $d$ function, the orbit average of Eq.~\eqref{eq:Q2m} is the quadrupole moment of a tilted ring,
\begin{equation}\label{eq:Q_ring}
    Q_{2m}(u')\propto d^{\,2}_{m0}(\iota)\,\e^{-im\Omega^{\rm w}_{\rm node}u'}.
\end{equation}

Inserting Eq.~\eqref{eq:Q_ring} into Eq.~\eqref{eq:tail_kernel} up to the plunge at $u_{\rm LR}$ and substituting $s=u-u'$, we obtain
\begin{equation}\label{eq:precession_s}
    h^{\rm tail}_{2m}(u)\propto \e^{-im\Omega^{\rm w}_{\rm node}u}\int_{u-u_{\rm LR}}^{\infty}\frac{\e^{im\Omega^{\rm w}_{\rm node}s}}{s^4}\diff s.
\end{equation}
In the early part of the tail, $\nu=|m|\Omega^{\rm w}_{\rm node}(u-u_{\rm LR})\ll1$, so we expand the exponential in the integrand. The terms up to $s^2$ give convergent integrals, and the $s^3$ term gives a logarithm,
\begin{multline}\label{eq:precession_series}
    \int_{u-u_{\rm LR}}^{\infty}\frac{\e^{im\Omega^{\rm w}_{\rm node}s}}{s^4}\diff s=\frac{1}{3(u-u_{\rm LR})^3}\\
        \times\left[1+\frac{3i\,{\rm sgn}(m)\,\nu}{2}-\frac{3\nu^2}{2}+\bigO(\nu^3\ln\nu)\right],
\end{multline}
The bracket equals $\e^{3i\,{\rm sgn}(m)\nu/2}(1-3\nu^2/8)$ up to the same order, so that
\begin{align}\label{eq:precession_integral}
    h^{\rm tail}_{2m}(u)&\propto\frac{\e^{im\Omega^{\rm w}_{\rm node}u/2}}{(u-u_{\rm LR})^3}\notag\\
    &\quad\times\left[1-\frac{3\nu^2}{8}+\bigO(\nu^3\ln\nu)\right],
\end{align}
where a constant phase has been absorbed into the proportionality. The bracket is real through order $\nu^2$, so $\arg h^{\rm tail}_{2m}=m\Omega^{\rm w}_{\rm node}u/2$ up to a constant and corrections of order $\nu^3\ln\nu$. Its derivative gives Eq.~\eqref{eq:tail_zeeman}. The $(u-u_{\rm LR})^{-3}$ decay holds while the nearly spherical part of the source lasts much longer than $u-u_{\rm LR}$. It is an intermediate regime, and the tail approaches the $u^{-4}$ decay of Eq.~\eqref{eq:tail_amplitude} at later times.

For the comparison with Eq.~\eqref{eq:tail_zeeman} in Fig.~\ref{fig:tail_zeeman}, we use \gls{ISSO} \glspl{ITP} with $\mu/M=10^{-5}$ and $x=0.1$, $0.2$, \ldots, $0.9$. The source starts $24000M$ before the \gls{ISSO} crossing and is turned on with an erfc window over the first $4000M$. For each mode, we extract the mean phase drift of the waveform,
\begin{align}\label{eq:drift}
    \Omega_m&=\frac{\arg h_{2m}(u_1)-\arg h_{2m}(u_0)}{u_1-u_0},\notag\\
    u_0-u_{\rm LR}&=300M,\quad u_1-u_{\rm LR}=\frac{0.3}{|m|\Omega^{\rm w}_{\rm node}},
\end{align}
with $u_1-u_{\rm LR}$ clipped to $[500M,2500M]$ and the $u_1$ of $|m|=1$ used for $m=0$. We average them over the inclinations to obtain the data points. The lines use $\Omega^{\rm w}_{\rm node}$ of the \gls{ISSO} with $x=0.5$.

\end{document}